\documentclass[lettersize,journal]{IEEEtran}
\usepackage{amsmath,amsfonts}
\usepackage{array}
\usepackage[caption=false,font=normalsize,labelfont=sf,textfont=sf]{subfig}
\usepackage{textcomp}
\usepackage{stfloats}
\usepackage{verbatim}
\usepackage{graphicx}
\usepackage{cite}
\usepackage{color}
\usepackage{xcolor}
\usepackage{amssymb}
\usepackage{textcomp}
\usepackage{pifont}
\usepackage{wasysym} 
\usepackage{hyperref}
\hypersetup{
    colorlinks=true,
    linkcolor=blue,
    filecolor=black,    
    urlcolor=black,
    citecolor=blue
}
\usepackage{orcidlink}
\usepackage{float}
\usepackage{soul}
\usepackage{placeins}
\usepackage{adjustbox}
\usepackage{multirow}
\usepackage{longtable} 
\usepackage{booktabs}
\usepackage[table]{xcolor}
\usepackage{pifont}
\usepackage{colortbl}
 
\definecolor{lightBG}{RGB}{217, 231, 240}
\newcommand{\lightBG}{\cellcolor{lightBG}}
\definecolor{coverageblue}{RGB}{0,70,240}
\newcommand{\pbar}[2]{%
  \ifnum#2=1\textcolor{coverageblue}{\rule{0.77ex}{#1}}%
  \else\textcolor{coverageblue!18}{\rule{0.77ex}{#1}}\fi}
\newcommand{\powerbars}[1]{%
  \pbar{0.8ex}{\ifnum#1>0 1\else0\fi}\kern1pt
  \pbar{1.3ex}{\ifnum#1>1 1\else0\fi}\kern1pt
  \pbar{1.8ex}{\ifnum#1>2 1\else0\fi}%
}
\newcommand{\cellbox}[1]{%
  \parbox[c][2\baselineskip][c]{\linewidth}{\centering#1}}
\newcommand{\High}{\cellbox{\powerbars{3}}}
\newcommand{\Med}{\cellbox{\powerbars{2}}}
\newcommand{\Low}{\cellbox{\powerbars{1}}}
\newcommand{\No}{%
\makebox[0pt][l]{\powerbars{0}}
\makebox[3ex][c]{\raisebox{0.3ex}{\scalebox{0.7}{\ding{53}}}}}

\newcommand{\circled}[1]{\textcircled{\scriptsize #1}}
\begin{document}

\title{Interference Management in Satellite Communication: \\ A Comprehensive Survey}

\author{
    Almoatssimbillah~Saifaldawla\textsuperscript{\orcidlink{0000-0003-1053-0649}},~\IEEEmembership{Member,~IEEE,} %
    Eva~Lagunas\textsuperscript{\orcidlink{0000-0002-9936-7245}},~\IEEEmembership{Senior Member,~IEEE,} %
    Abuzar~B.~M.~Adam\textsuperscript{\orcidlink{0000-0002-9231-9734}},~\IEEEmembership{Member,~IEEE,} %
    Mahdis~Jalali\textsuperscript{\orcidlink{0000-0001-8474-1989}},~\IEEEmembership{Member,~IEEE,} %
    Reza~Mahin~Zaeem\textsuperscript{\orcidlink{0000-0002-8628-8900}},~\IEEEmembership{Member,~IEEE,} %
    Mario~R.~Camana\textsuperscript{\orcidlink{0000-0002-1953-872X}},~\IEEEmembership{Member,~IEEE,} %
    Sirine~Ben~Ati\textsuperscript{\orcidlink{0009-0001-0614-8458}},~\IEEEmembership{Student Member,~IEEE,} %
    Carla~E.~Garcia\textsuperscript{\orcidlink{0000-0003-4692-253X}},~\IEEEmembership{Member,~IEEE,} %
    Flor~Ortiz\textsuperscript{\orcidlink{0000-0002-2280-4689}},~\IEEEmembership{Member,~IEEE,} %
    Symeon~Chatzinotas\textsuperscript{\orcidlink{0000-0001-5122-0001}},~\IEEEmembership{Fellow,~IEEE,} %
    and Bj\"orn~Ottersten\textsuperscript{\orcidlink{0000-0003-2298-6774}},~\IEEEmembership{Fellow,~IEEE} 
\thanks{A.~Saifaldawla, E.~Lagunas, A.~B.~M.~Adam, M.~Jalali, R.~M.~Zaeem, M.~R.~Camana, S.~B.~Ati,  and C.~E.~Garcia are with the SnT–Interdisciplinary Centre for Security, Reliability and Trust, University of Luxembourg, 1855 Luxembourg City, Luxembourg. \textit{Corresponding author: Almoatssimbillah Saifaldawla} (e-mail: moatssim.saifaldawla@uni.lu).} 
\thanks{F.~Ortiz is with LIST-Luxembourg Institute of Science and Technology, 4362 Esch-sur-Alzette, Luxembourg}
\thanks{S.~Chatzinotas is with SnT, University of Luxembourg, 1855 Luxembourg City, Luxembourg, and with the College of Electronics \& Information, Kyung Hee University, Yongin-si, 17104, Korea.}
\thanks{B.~Ottersten is with SnT, University of Luxembourg, 1855 Luxembourg City, Luxembourg, and KTH Royal Institute of Technology, SE-100 44 Stockholm, Sweden}}

\markboth{Submitted to IEEE}%
{Saifaldawla \MakeLowercase{et al.}:  Interference Management in Satellite Communication: A Comprehensive Survey}


\maketitle
\bstctlcite{IEEEexample:BSTcontrol}

\begin{abstract}

The rapid densification of satellite communication (SatCom) systems, driven by the deployment of large non-geostationary orbit (NGSO) constellations, has transformed interference from a manageable coordination problem into a dynamic, large-scale, and increasingly adversarial challenge. This survey provides a comprehensive treatment of interference management in SatCom, from regulatory frameworks to signal-processing, spatial, and resource-management techniques, with particular attention to artificial intelligence (AI)-based methods. We review the ITU, FCC, and 3GPP frameworks that set the protection targets, including the recent shift from equivalent power flux-density (EPFD) limits toward service-based criteria, and discuss where current techniques fall short of them. We introduce the W$^{3}$H taxonomy, which classifies each technique by \emph{Who} acts (source, victim, coordinated), \emph{When} it acts (proactive, reactive), \emph{Where} it executes (on-board, on-ground, on-user, network-level), and \emph{How} it is realized (model-based, AI-based, hybrid). Using this taxonomy, we review representative works across the four phases of the interference management lifecycle, namely avoidance, detection, analysis, and mitigation. We group the works by the question each technique answers rather than by whether it is learned or model-based, and annotate each one with its scenario, interference type, W$^{3}$H code, method, metrics, and validation settings. We discuss how model-based techniques remain the operational backbone, while AI-based techniques help where models are incomplete. Finally, we outline research gaps, open challenges, and opportunities for future interference-resilient satellite systems.

\end{abstract}


\section{Introduction} \label{Sec_introduction} 

\subsection{Motivation}
\IEEEPARstart{T}{he} satellite communications (SatCom) landscape is undergoing an unprecedented transformation. Massive non-geostationary orbit (NGSO) constellations are being deployed to deliver global broadband, backhaul, Internet of Things (IoT) connectivity, and, most recently, direct-to-device (D2D) services to unmodified handsets, complementing legacy fixed-satellite services (FSS) in the geostationary orbit (GSO)~\cite{9210567, 9852737, Hussein2025D2D_EU}. In parallel, the 3rd Generation Partnership Project (3GPP) has  {integrated satellite access into the cellular ecosystem, beginning with support for} non-terrestrial networks (NTNs) {in Release 17 and continuing with enhancements in 5G-Advanced}~\cite{3GPP21818, 3GPP21919 }. This growth is {constrained by the finite spectrum available to} low Earth orbit (LEO) mega-constellations, legacy {GSO networks}, and, increasingly, terrestrial services operating in shared or adjacent bands. Interference can therefore arise both within and across these systems~\cite{Braun19, 10842950}.


Traditional interference management, {including} static frequency planning, system design, and link margins, was {developed for the relatively stable geometry of GSO networks}~\cite{ozturk2024comparative}. {In NGSO systems}, where geometry changes within seconds, the scale of coordination (tens of thousands of satellite pairs), and the latency of human-in-the-loop response {strain} these mechanisms~\cite{Jalali2022radio}. {Even when frequency assignments remain fixed, orbital motion can bring a co-channel transmitter into a receiver's main beam, leaving only a short interval in which to detect the interference and respond.} Model-based techniques, which predict the interference from physical models of radio propagation, transmitter and receiver characteristics, satellite motion, and traffic, remain the reference when their models hold, but their complexity and computation time can make them impractical at NGSO time scales, and their assumptions may not reflect the actual system, e.g., when channel state information (CSI) is unavailable, or the interferer is unknown. Where relevant data are available, artificial intelligence (AI) complements them, which has motivated a rapidly growing body of work applying AI across the interference management chain, from data-driven detection to learned beamforming and multi-agent resource management, {alongside 3GPP's Release 18 study of AI and machine learning (ML) for the New Radio (NR) air interface, including beam management}~\cite{3GPP21818}. This survey focuses on interference management for \emph{SatCom} systems, spanning {GSO and NGSO networks} and their coexistence with terrestrial networks (TNs).

\subsection{Related Surveys and Contributions} 

Related works can be grouped into three families {according to the role that interference management plays in each survey}.

\subsubsection{General SatCom Surveys}
Recent surveys provided comprehensive overviews of advances and key issues in modern SatCom systems~\cite{9210567, 9852737, 10256078, 10745905}. In these articles, interference management appears mainly through spectrum coexistence, traditional avoidance and mitigation methods, and the International Telecommunication Union (ITU) framework; it is treated as a supporting theme rather than in depth, and AI-driven interference management is not covered.

\subsubsection{AI in SatCom Surveys}
A second group of surveys concentrates on AI applications in SatCom, addressing interference within a broader learning-driven scope~\cite{bakambekova2024interplay , 10886927,  adam2025generative, 10813004,  Mahboob2024Revolutionizing}. {These surveys cover} interference-related tasks such as detection and resource-management-based mitigation {as individual AI use cases.} Across this group, AI is the unifying axis, and interference is only one of several application domains, so conventional methods receive limited attention.

\begin{table*}[!htbp]
\centering
\scriptsize
\caption{Related Articles on SatCom Interference Management. Coverage: (\powerbars{3}: High, \powerbars{2}: Medium, \powerbars{1}: Low, \No : No Coverage)}
\label{tab_survey_comparison}
\begin{adjustbox}{width=2\columnwidth}
\begin{tabular}{ |c|c|m{6.7cm}|>{\raggedright\arraybackslash}p{0.5cm} |>{\centering\arraybackslash}p{0.5cm} |>{\centering\arraybackslash}p{0.5cm} |>{\centering\arraybackslash}p{0.5cm} |>{\centering\arraybackslash}p{0.6cm} |>{\centering\arraybackslash}p{0.5cm} |>{\centering\arraybackslash}p{0.5cm} |>{\centering\arraybackslash}p{0.5cm} |>{\centering\arraybackslash}p{0.5cm}| }
\hline

\multirow{2}{*}{\textbf{Ref. }} & \multirow{2}{*}{\textbf{Year}} &  \multirow{2}{*}{\textbf{Main Focus}} & \multicolumn{5}{c|}{\textbf{Management Level}} & \multicolumn{2}{c|}{\textbf{Intentionality}} & \multicolumn{2}{c|}{\textbf{Methods}} \\ \cline{4-12}
 & & & \textbf{RG.} & \textbf{AV.} & \textbf{DT.} & \textbf{AN.} & \textbf{MT.} & \textbf{UNI.} & \textbf{INT.} & \textbf{TR.} & \textbf{AI} \\ \hline

\cite{perezneira2019signal}$^{\dagger}$ & 2019 & Signal processing approaches for efficient interference mitigation for high-throughput GSO satellites. & \No & \No & \Low & \No & \Med & \Med & \Low & \Med & \No \\ \hline

\cite{Elgamoudi2021} & 2021 & Geolocation measurements and tracking filters for RFI sources in wireless and satellite systems. & \No & \No & \Low & \High & \Low & \Med & \Med & \High & \Low \\ \hline

\cite{9749196}$^{\dagger}$ & 2022 & Interference mitigation technologies in the integrated terrestrial and satellite multibeam systems. & \No & \No & \No & \No & \High & \Med & \No & \Med & \No \\ \hline

\cite{zhang2022spectrum}$^{\dagger}$ & 2022 & Spectrum sharing between aerial/space and terrestrial networks in SAGINs. & \High & \Med & \Med & \No & \Med & \High & \No & \Med & \Low \\ \hline

\cite{Tedeschi2022Satellite} & 2022 & Link-layer SatCom security: anti-spoofing, anti-jamming, and cryptography. & \Low & \Low & \Med & \Low & \High & \No & \High & \High & \Med \\ \hline

\cite{He2023} & 2023 & Analysis and avoidance of the co-frequency interference between NGSO satellites. & \No & \High & \No & \Med & \Med & \High & \No & \High & \No \\ \hline

\cite{Yue2023Low} & 2023 & LEO vulnerabilities, potential security attacks, reliability risks, and enhancement solutions. & \Low & \No & \High & \Low & \Med & \Low & \High & \High & \High \\ \hline

\cite{10769081} & 2025 & Dynamic spectrum sharing and interference management in LEO satellite--terrestrial integrated networks. & \No & \Med & \Med & \Low & \Med & \Med & \No & \High & \Med \\ \hline

\cite{de2025intelligent} & 2025 & Intelligent, cognitive-radio-based dynamic spectrum management for SatCom. & \High & \Low & \Med & \Low & \Med & \High & \No & \Med & \High \\ \hline

\cite{aygur2025narrowband} & 2025 & Models, sources, and time--frequency mitigation of narrowband interference in terrestrial and satellite systems. & \No & \No & \Low & \Low & \Med & \Med & \Med & \Med & \Med \\ \hline

\cite{11309727} & 2026 & GenAI models for security issues in SAGINs compared to traditional AI models. & \No & \No & \High & \Low & \High & \No & \High & \Low & \High \\ \hline

\cite{Flor2026Emerging}$^{\dagger}$ & 2026 & NGSO-GSO coexistence regulations and interference management techniques. & \High & \Low & \Med & \No & \Med & \Med & \No & \Med & \Med \\ \hline

\cite{Ferreira2026Spectral} & 2026 & Cooperative and non-cooperative mitigation strategies and AI-based detection for NGSO--GSO coexistence. & \Low & \Low & \Med & \Low & \Med & \High & \No & \High & \Med \\ \hline

\cite{Shang2026Spectrum} & 2026 & Satellite--terrestrial spectrum-sharing frameworks and interference-management approaches. & \Low & \Med & \Low & \Low & \Med & \High & \No & \Med & \Low \\ \hline

\cite{Si2026leo} & 2026 & Interference mitigation in LEO by the timescale of action: long-term planning, short-term scheduling, instantaneous decisions. & \Low & \Med & \No & \No & \High & \High & \High & \High & \Med \\ \hline

\multicolumn{2}{|c|}{\textbf{Ours}} & Avoidance, detection, analysis, and mitigation of interference across SatCom systems, assessed by who acts, when, where, and how. & \High & \High & \High & \High & \High & \High & \High & \High & \High \\ \hline

\end{tabular}
\end{adjustbox}
\begin{minipage}{0.95\textwidth}
\footnotesize
\textbf{\\ Abbreviations:} \textbf{RG.}: Regulatory; \textbf{AV.}: Avoidance; \textbf{DT.}: Detection; \textbf{AN.}: Analysis; \textbf{MT.}: Mitigation; \textbf{UNI.}: Unintentional Interference; \textbf{INT.}: Intentional Interference; \textbf{TR.}: Traditional Techniques; \textbf{AI}: AI-based Techniques. \\
$^{\dagger}$Magazine or short overview article. 
\end{minipage}
\end{table*}
 
\subsubsection{Interference in SatCom Surveys}

A more focused group of works tackles interference and spectrum management strategies in SatCom directly. Full-length surveys address co-frequency interference (CFI) between NGSO systems~\cite{He2023}, geolocation and tracking of radio-frequency interference (RFI) sources~\cite{Elgamoudi2021}, NGSO--GSO coexistence~\cite{Ferreira2026Spectral}, cognitive spectrum management~\cite{de2025intelligent}, spectrum sharing between NTNs and TNs~\cite{10769081, Shang2026Spectrum}, narrowband interference mitigation in terrestrial and satellite systems~\cite{aygur2025narrowband}, interference mitigation in LEO systems~\cite{Si2026leo}, and security threats, including jamming, in satellite and integrated networks~\cite{Yue2023Low,11309727, Tedeschi2022Satellite}. Shorter overview articles cover signal processing for high-throughput satellites~\cite{perezneira2019signal}, spectrum sharing in integrated terrestrial--satellite systems~\cite{9749196} and space--air--ground integrated networks (SAGINs)~\cite{zhang2022spectrum}, and NGSO--GSO coexistence~\cite{Flor2026Emerging}.

While these prior surveys address interference within narrower scopes, a work that unifies regulatory, avoidance, detection, analysis, and mitigation of interference across SatCom systems into a single, application-oriented structure is still missing. Table~\ref{tab_survey_comparison} positions our work against the most relevant existing surveys {and highlights the remaining gap. A reader seeking to compare techniques across avoidance, detection, analysis, and mitigation must also determine who can act, when action is needed, where the technique can run, and how it can be implemented. This survey applies those same questions across SatCom systems.} Our main contributions are summarized as follows:
\begin{itemize}
    \item We present an end-to-end treatment of interference management in SatCom, from established signal-processing, spatial, and resource-management techniques to state-of-the-art (SoTA) AI-based methods, addressing both unintentional and intentional interference.
    \item We review the regulatory and standardization landscape (ITU Radio Regulations, World Radiocommunication Conference (WRC) outcomes, Federal Communications Commission (FCC) rules, and 3GPP NTN specifications) and analyze its interplay with, and limitations relative to, emerging technical solutions.
    \item We propose the W$^{3}$H taxonomy, which classifies each technique by \emph{who} acts, \emph{when}, \emph{where}, and \emph{how}, and use it as a common vocabulary throughout the survey.
    \item We organize the technical review around the four phases of the interference management lifecycle: avoidance, detection, analysis, and mitigation. 
    \item We group techniques by function and mark their realization on the \emph{how} axis, treating AI-based methods as part of NTN design rather than as a separate category.
    \item We identify interference management trade-offs, implementation and AI-specific challenges, and outline future research directions. 
\end{itemize}

\subsection{Survey Methodology and Organization}
\label{sec:methdology}
We surveyed peer-reviewed journal and conference publications, standards documents of the ITU Radiocommunication Sector (ITU-R), 3GPP, and the European Telecommunications Standards Institute (ETSI), and regulatory filings, covering both implemented techniques and SoTA approaches, including AI methods. We included works that address inter-system interference in SatCom systems or present techniques directly transferable to them.  We do not consider intra-system interference, e.g., self-interference and interference among the beams or users of the same system: although it can still be difficult to manage in a full-frequency-reuse (FFR) multibeam payload~\cite{okati2022stochastic}, a single operator can coordinate its own beams, carriers, and terminals, whereas inter-system interference involves a source and a victim owned by different operators. Interference management for global navigation satellite systems (GNSS) and Earth observation (EO) is also outside the scope of this work, because their signals and objectives differ from those of communication links~\cite{8882350}. 
 
We retain, for each lifecycle phase, a variety of works per technique family, prioritizing archival quality, methodological novelty, and validation strength. Validation strength is graded in increasing order of realism: \circled{1}~\textbf{Ana}lytical: closed-form or theoretical derivation; \circled{2}~\textbf{Sim}ulation: synthetic signals/data, software only (simulations driven by real orbital data or regulatory filings, e.g., two-line element sets (TLEs) or FCC/ITU filings, are marked \textbf{Sim}$^{\dagger}$); \circled{3}~\textbf{Testbed}: signals transmitted and received through real radio hardware (e.g., channel emulator, software-defined radio (SDR)); and \circled{4}~\textbf{Real}: signals/data collected from operational systems (e.g., in-orbit satellites or field measurement campaigns), regardless of the capture hardware. Moreover, to keep the comparison tables compact, each work is tagged with the scenario notation SYSTEM$_{\rm NODE}\rightarrow$SYSTEM$_{\rm NODE}$, where the left-hand side is the interfering system and node and the right-hand side is the victim (``$\leftrightarrow$'' denotes mutual interference). ``SatCom'' denotes a satellite system whose orbit is not specified, and ``Any'' denotes a source that the work leaves unspecified. When a work does not single out a node, only the system is given. Nodes are satellite payload (SAT); gateways (GWs), i.e., operator ground stations that connect the satellite to the core network; user terminals (UTs), fixed or moving, mostly NGSO terminals with planar phased arrays; Earth stations (ESs), i.e., fixed user stations with reflector antennas, mostly in GSO systems; ESs in motion (ESIMs) on vehicles, ships, or aircraft; user equipment (UE), i.e., handheld devices served by a TN or directly by a satellite; terrestrial base stations (BSs) and fixed-service stations (FSs); unmanned aerial vehicles (UAVs). The ``RFI type'' column gives the interfered link in brackets ([--] when not stated) followed by the interference type of Section~\ref{Sec_background}, ``KPI(s)'' describes some of the key performance indicators a paper used, and the last column gives the frequency band ([--] when not stated) followed by the evaluation type.

\begin{figure*}
\centering
\includegraphics[width=1.6\columnwidth]{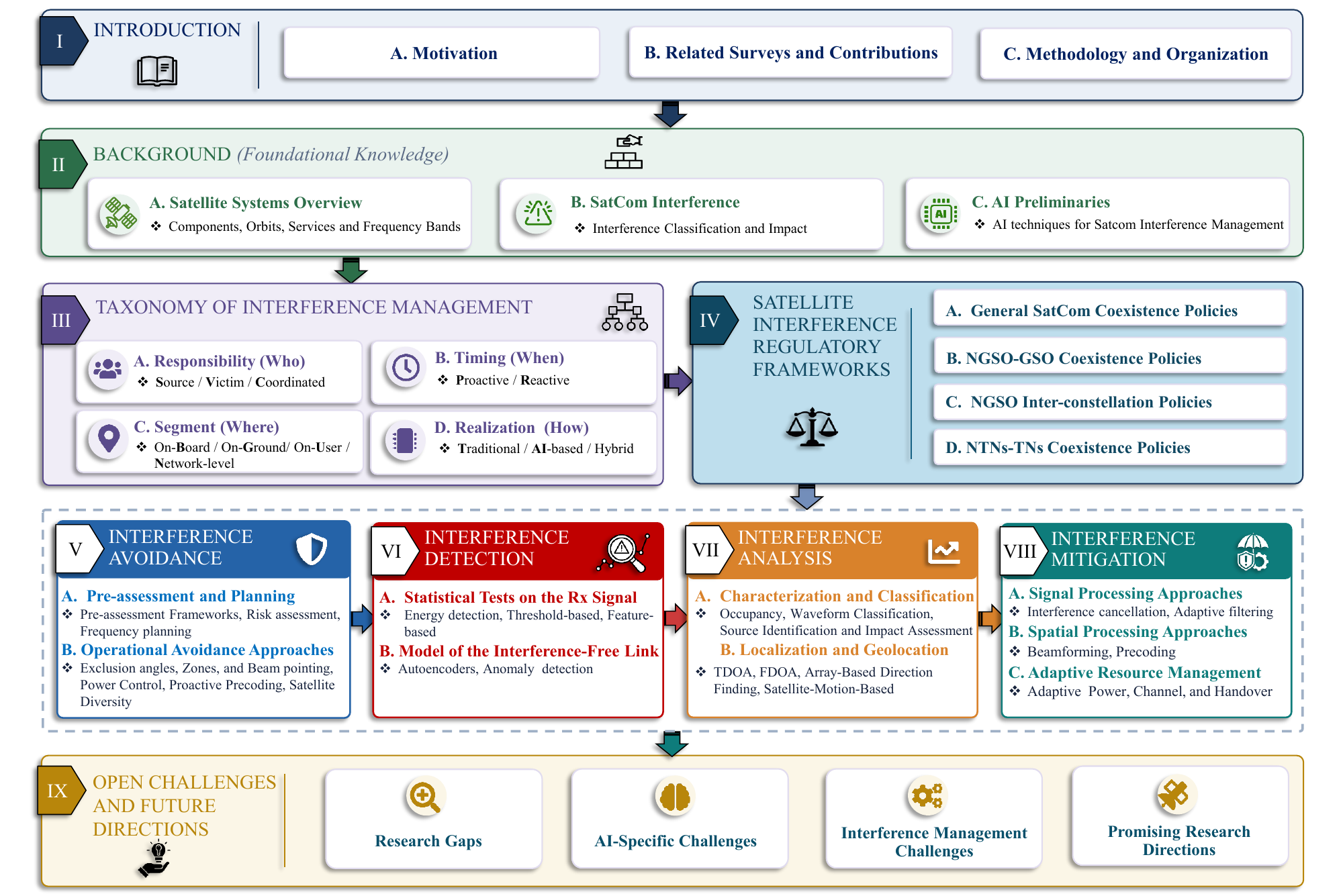}
\caption{Survey Structure.}
\label{fig_sections_overview}
\end{figure*}

The remainder of this paper is organized as follows: Section \ref{Sec_background} provides technical background on SatCom systems and interference types. Section \ref{Sec_taxonomy} presents our interference management taxonomy. Section \ref{Sec_regulation} discusses the current radio regulations and spectrum sharing strategies in satellite communication. Sections \ref{Sec_avoidance}--\ref{Sec_mitigation} detail the SoTA techniques for interference avoidance, detection, analysis, and mitigation, respectively. Section \ref{Sec_future} discusses future research directions and challenges, and Section \ref{Sec_conclusion} concludes the survey. Fig. \ref{fig_sections_overview} presents a visual overview of the survey sections.

\section{Background} 
\label{Sec_background}

\subsection{Satellite Systems Overview}

\subsubsection{Satellite Communication Components}  

Satellite communication systems consist of three primary segments: the space segment (satellites and inter-satellite links (ISLs)), the ground segment (gateways, telemetry, tracking and command (TT\&C) stations, and network control), and the user segment (fixed terminals, e.g.,  very small aperture terminals (VSATs), and mobile terminals)~\cite{9210567}. The link from a terminal or gateway to a satellite is the uplink (UL), the link from a satellite to a terminal or gateway is the downlink (DL), and the interfered link of a scenario is the one whose receiver is disturbed. Satellites are classified by orbit altitude; \circled{1}~\textbf{GSO:} Located at exactly 35,786~km altitude, GSO satellites maintain fixed positions relative to Earth, providing continuous coverage over approximately one-third of the Earth's surface. They offer advantages in coverage consistency and network simplicity, and their terminals need no satellite tracking, but suffer from high latency ($\sim$500 ms round trip) and large path loss. \circled{2}~\textbf{Medium Earth Orbit (MEO):} Operating between about 2,000 km and the GSO altitude, MEO satellites (e.g., SES O3b, mPOWER and MEOSphere) offer lower latency than GSO ($\sim$100--150~ms round trip) while requiring fewer satellites than LEO for global coverage. They are particularly suitable for regional broadband services. \circled{3}~\textbf{LEO:} At about 160--2,000~km altitude, with very low Earth orbits (VLEOs) at the lower end, LEO constellations (e.g., Starlink, OneWeb) provide ultra-low latency ($\sim$50 ms round trip) and reduced path loss but require hundreds to thousands of satellites for continuous coverage, and terminals that track fast-moving satellites and do handover. Their dynamic nature introduces significant challenges for interference management and network coordination.

Starlink alone has outlined plans for about 42,000 satellites, Amazon's Kuiper plans 3,000, and Chinese operators have filed applications with the ITU for a further 13,000~\cite{Si2026leo}; SpaceX has since received FCC authorization for up to one million more satellites to operate as orbital data centers, relying on optical links and utilizing radio frequencies for backup control links only~\cite{SpaceX2026ODC}. The payload architecture determines \emph{where} interference management can run. Transparent (bent-pipe) payloads only frequency-convert and amplify, so any signal-level intelligence must reside on-ground; regenerative payloads demodulate on-board and, together with on-board processors and AI accelerators, enable various on-board functions such as interference detection, beamforming, and resource allocation at the price of strict power, mass, and radiation-tolerance constraints~\cite{9210567, 10886927}.

\subsubsection{Satellite Services and Frequency Bands}

In this paper, the most relevant satellite service categories are: \circled{1}~\textbf{FSS:} serves fixed ESs. \circled{2}~\textbf{Mobile Satellite Service (MSS):} serves mobile ESs. \circled{3}~\textbf{Broadcasting Satellite Service (BSS):} serves direct-to-home (DTH) broadcasting. 

In high-density environments, satellites primarily complement TN applications, while in rural or remote areas, they bridge the digital divide by backhauling isolated access points and providing direct connectivity for residential or agricultural IoT where terrestrial fiber deployment is economically unfeasible. Over oceans, deserts, and in flight, satellites are often the only source of connectivity.

SatCom systems operate in several bands allocated in Article~5 of the ITU Radio Regulations (RR)~\cite{ITU_RR_2024}, where the band edges differ slightly among the three ITU Regions (Europe/Africa/Middle East, the Americas, and Asia--Pacific). The bands are named here by their conventional letter designations, with approximate SatCom allocations:  \circled{1}~\textbf{L-band} (1--2~GHz) and \circled{2}~\textbf{S-band} (2--4~GHz) are widely used by MSS, GNSS, IoT, and D2D (around 2~GHz) services because of their favorable propagation under adverse weather conditions. \circled{3}~\textbf{C-band} (about 3.4--4.2~GHz DL and 5.85--6.725~GHz UL) remains a preferred choice for FSS and TV distribution due to its low rain attenuation, particularly in tropical regions. \circled{4}~\textbf{X-band} (around 7--8~GHz) is primarily used for governmental and defense applications. \circled{5}~\textbf{Ku-band} (about 10.7--14.5~GHz) is extensively employed for DTH, VSAT networks, and broadband access (e.g., Starlink and OneWeb), while \circled{6}~\textbf{Ka-band} (about 17.3--21.2~GHz DL and 27--31~GHz UL) has become the principal band for high-throughput satellite (HTS) and very high throughput satellite (VHTS) systems owing to its larger available bandwidth. \circled{7}~\textbf{Q/V-band} (about 37.5--52.4~GHz) is being introduced mainly for high-capacity feeder links, although it requires advanced mitigation of propagation impairments due to increased atmospheric attenuation.

\subsubsection{Satellite Channel Modeling}

Satellite propagation and interference coupling depend on orbital geometry, slant range, antenna gain and pointing, carrier frequency, and the surrounding environment. For a nominal line-of-sight (LoS) link, the received power follows the Friis-based link budget~\cite{1697062},
\begin{equation}
\label{eq:linkbudget}
P_{\mathrm{Rx}} =
P_{\mathrm{Tx}}G_{\mathrm{Tx}}(\theta)G_{\mathrm{Rx}}(\phi)
\left(\frac{c}{4\pi df}\right)^2 L_{\mathrm{a}}^{-1},
\end{equation}
where $G_{\mathrm{Tx}}(\theta)$ and $G_{\mathrm{Rx}}(\phi)$ are linear transmit and receive antenna gains toward the off-axis angles $\theta$ and $\phi$, $d$ is slant range, $f$ is carrier frequency, and $L_{\mathrm{a}}$ is the additional loss factor (e.g., atmospheric loss, rain, polarization mismatch). 
 For $K$ co-channel interferers, the power-domain signal-to-interference-plus-noise ratio (SINR) is,
\begin{equation}
\label{eq:sinr}
\mathrm{SINR} =
\frac{P_{\mathrm{Rx}}}
{\sum_{k=1}^{K}(I_k) + N_0B},
\end{equation}
where $P_{\mathrm{Rx}}$ is the desired-signal power, $N_0B$ is the receiver noise power, and $I_k$ is the in-band power from interferer $k$ after receiver filtering, governed by its link losses and off-axis antenna gains. At waveform level, the complex baseband samples collected by an $N_{\mathrm{r}}$-element receiver are,
\begin{equation}
\label{eq:rx}
\mathbf{y}[n] = \sum_{k=0}^{K}\sqrt{P_k\beta_k}\,g_k[n]\,e^{j2\pi f_{D,k} n T_{\mathrm{s}}}\,\mathbf{a}(\vartheta_k)\,s_k[n] + \mathbf{z}[n],
\end{equation}
where $k=0$ denotes the desired signal and $k=1,\dots,K$ the interferers, $s_k[n]$ is the unit-power transmitted signal (propagation delays absorbed), $P_k$ is the transmit power of path $k$ and $\beta_k$ its large-scale gain, i.e., the antenna gains, free-space loss, and additional losses of~\eqref{eq:linkbudget}, so that $P_k\beta_k$ is the received power per antenna element ($P_{\mathrm{Rx}}$ for $k=0$ and $I_k$ for $k\geq1$ in~\eqref{eq:sinr}), $g_k[n]$ is the small-scale fading gain with $\mathbb{E}\{|g_k|^2\}=1$ ($g_k=1$ for pure LoS), $f_{D,k}$ is the Doppler shift, assumed constant over the observation window (negligible for GSO links with fixed terminals), $T_{\mathrm{s}}$ is the sampling period, $\mathbf{a}(\vartheta_k)$ is the array response toward the direction of arrival (DOA) $\vartheta_k$, and $\mathbf{z}[n]\sim\mathcal{CN}(\mathbf{0},N_0B\,\mathbf{I}_{N_r})$ is the receiver noise. Fading (e.g., Rician, Rayleigh, Nakagami-$m$), time-varying delay for NGSO satellites, and Doppler ($f_D(t)\approx-(f/c) \dot d(t)$) shape interference coupling, so channel-model fidelity and the update rate of interference estimates should match the timescale of the management task~\cite{Baeza2022}.

\subsection{Interference in Satellite Communication }  

Interference is formally defined by the ITU as “\textit{The effect of unwanted energy due to one or a combination of emissions, radiations, or inductions upon reception in a radio-communication system, manifested by any performance degradation, misinterpretation, or loss of information which could be extracted in the absence of such unwanted energy}”~\cite{ITU_RR_2024}. For wireless communication signals, which are electromagnetic waves, interference is known as RFI or electromagnetic interference (EMI). It arises when multiple transmissions overlap in time, frequency, and/or spatial domains, deteriorating the performance or even leading to a malfunction of the system or service unavailability. Interference is a primary performance-limiting factor in SatCom, as it reduces signal quality, spectral efficiency, and quality of service (QoS). Eventually, it leads to user dissatisfaction and revenue losses for satellite operators. In modern satellite networks, the interference phenomenon is increasingly pronounced due to multi-beam payloads, aggressive frequency reuse, spectrum sharing, and the coexistence of heterogeneous space, aerial, and terrestrial networks~\cite{10745905 }. SatCom interference can be classified from many perspectives. We provide here \textbf{five} complementary dimensions, and a given event takes one type in each; an in-line event, for instance, is co-frequency, and it is permissible or harmful depending on its level.

\subsubsection{Severity of Impact}
The ITU RR distinguish three levels of interference~\cite {ITU_RR_2024}. \circled{1}~{Permissible} complies with the quantitative sharing criteria of the RR or of ITU-R Recommendations, which limit both its level and its duration, so short high levels or long low levels are tolerated. \circled{2}~{Accepted} exceeds these criteria but has been agreed between the administrations concerned, without prejudice to others. \circled{3}~{Harmful} severely degrades, obstructs, or repeatedly interrupts a radiocommunication service operating in accordance with the RR; it is the level that the protection criteria of Section~\ref{Sec_regulation} are designed to prevent.

\subsubsection{Intentionality}
\circled{1}~{Unintentional} interference results from coexistence geometry, adjacent-system emissions, operational error, or equipment fault~\cite{10842950}. It is continuous or transient, and geometry-driven transients, such as \emph{in-line} events that last only while satellites are aligned, are predictable from ephemeris and are therefore the main target of avoidance (Section~\ref{Sec_avoidance}). \circled{2}~{Intentional} interference consists of deliberate emissions that deny (\emph{jamming}) or deceive (\emph{spoofing}, i.e., counterfeit signals) a service, typically in electronic warfare~\cite{Yue2023Low}. Because a jammer is not bound by any coordination agreement, it can adapt its waveform and power to the victim's countermeasures and is often mobile; geometry-based prediction offers little protection against it, and the burden shifts to victim-side detection, analysis, and mitigation. Passive threats such as eavesdropping emit no energy and are therefore not interference under the ITU definition; they are outside the scope of this survey.

\subsubsection{Spectral Occupancy}
\circled{1}~{Narrowband interference (NBI)} occupies a small fraction of the victim bandwidth (single or multiple tones, partial band) and can be excised, e.g., by notch filtering, whereas \circled{2}~{Wideband interference (WBI)} occupies most of it and requires spatial or separation-based mitigation~\cite{aygur2025narrowband}.

\subsubsection{Operational Scope}
\circled{1}~{Inter-system/cross-system interference} arises between distinct systems, e.g., GSO--NGSO, NGSO--NGSO, satellite--terrestrial, or satellite--UAV~\cite{ozturk2024comparative}; this survey focuses on these types, whereas \circled{2}~{Intra-system interference} stays within one operator's system and stems from multi-beam reuse, adjacent-channel leakage, or transceiver self-interference. Independently, interference is \circled{3}~{Single-entry interference} when it comes from one system or emitter and \circled{4}~{Aggregate interference} when it sums the contributions of all emitters of one or several systems. Regulatory limits are specified for both~\cite{ITU_RR_2024}, but it is the aggregate that challenges coexistence in dense skies.

\subsubsection{Physical-layer Mechanism} \circled{1}~{Co-frequency or co-channel interference (CFI/CCI)}, i.e., same-channel overlap, dominates spectrum-sharing scenarios~\cite{He2023}; \emph{in-line} CFI, its geometry-driven case, occurs when an interferer link points at the main beam of another system's link. \circled{2}~{Adjacent-channel interference (ACI)} is spectral leakage from neighboring channels due to imperfect filtering~\cite{8292742}. \circled{3}~{Out-of-band (OOB) emissions} fall just outside the assigned channel, and \circled{4}~{Intermodulation (IM)} products of two or more carriers, e.g., in a transponder amplifier, fall into victim channels~\cite{perezneira2019signal}. \circled{5}~{Inter-beam interference (IBI)} between beams of the same or different satellites is driven by aggressive frequency reuse and limited beam isolation~\cite{8467316}. Finally, multi-user/co-user (MUI/CUI) and inter-symbol (ISI) interference are mostly intra-system effects that the operator manages through its own scheduling, precoding, and equalization~\cite{11011499}.

\begin{figure}[!t]
\centering
\includegraphics[width=3.0in]{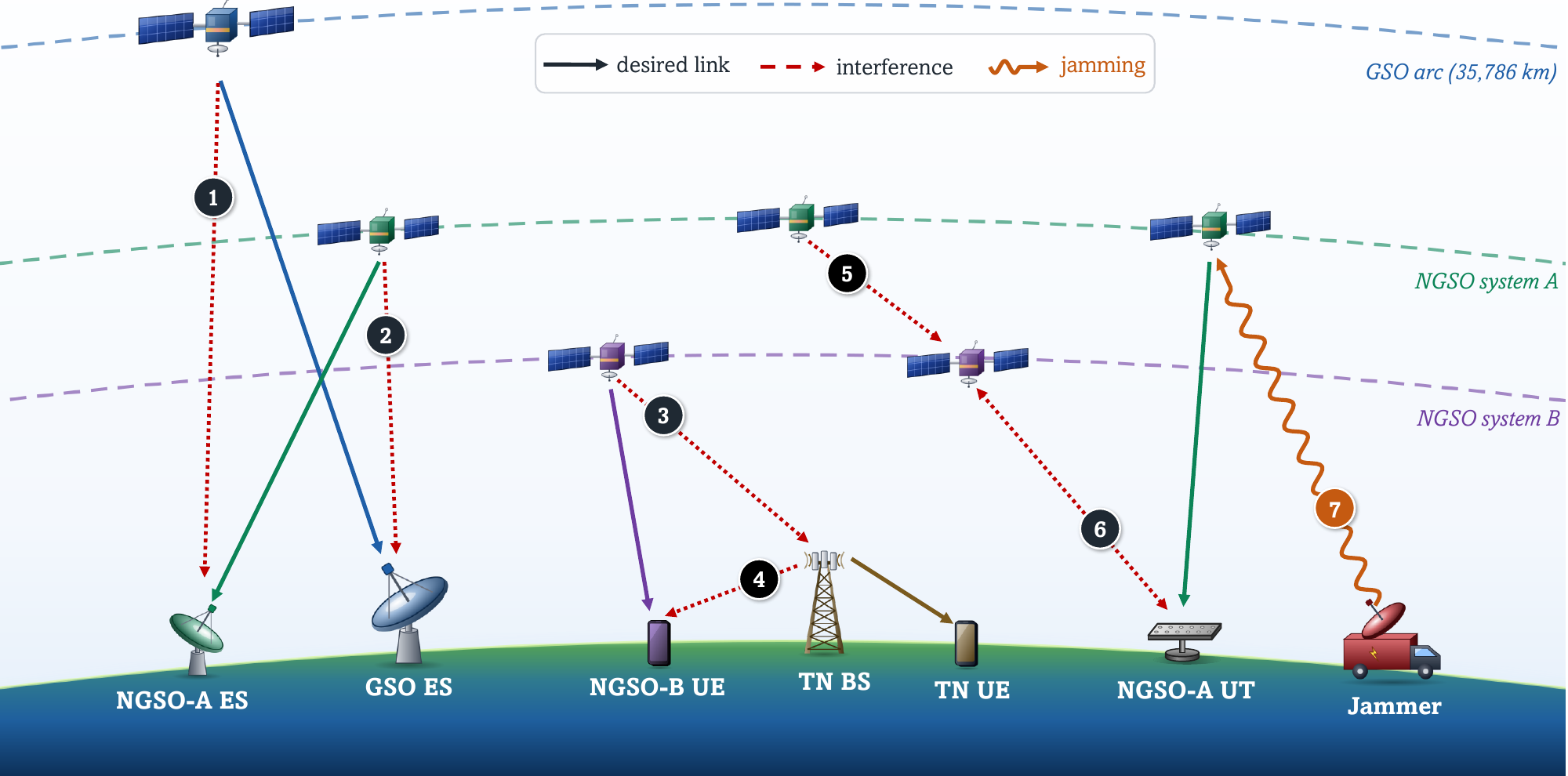}
\caption{Representative interference scenarios in next-generation SatCom: \circled{1} GSO$_{\rm SAT}\rightarrow$NGSO$_{\rm ES}$; \circled{2} NGSO$_{\rm SAT}\rightarrow$GSO$_{\rm ES}$; \circled{3} NGSO$_{\rm SAT}\rightarrow$TN$_{\rm BS}$; \circled{4} TN$_{\rm BS}\rightarrow$NGSO$_{\rm UE}$ (D2D); \circled{5} NGSO$_{\rm SAT}\rightarrow$NGSO$_{\rm SAT}$; \circled{6} NGSO$_{\rm SAT}\leftrightarrow$NGSO$_{\rm UT}$; and \circled{7} Jammer$\rightarrow$NGSO$_{\rm SAT}$.}
\label{fig_scenarios}
\end{figure}

Interference can also be categorized by the link it affects (UL, DL, or ISL), which the comparison tables give in brackets. CFI is the dominant type in SatCom, and it overlaps with other types (e.g., IBI, NBI, WBI, and jamming). Fig.~\ref{fig_scenarios} illustrates representative SatCom interference scenarios.

\subsection{AI Preliminaries for SatCom Interference Management}
\label{Sec_background_ai}

AI provides data-driven methods for estimating, predicting, and controlling RFI when the underlying propagation, interference, or network dynamics are difficult to characterize accurately with tractable models. Machine learning is the principal AI framework used for these tasks, while deep learning employs multilayer neural networks to learn representations directly from high-dimensional observations~\cite{bakambekova2024interplay}. AI complements physical-layer modeling, regulatory constraints, and established signal processing, rather than replacing them,  when models are inaccurate or too slow, or their parameters (e.g., CSI) are unknown~\cite{perezneira2019signal}.

\subsubsection{Interference Management as a Learning Problem}
Most learning-based interference-management functions can be written as
\begin{equation}
\hat{\boldsymbol{\eta}} = f_{\boldsymbol{\theta}}(\mathbf{x}),
\label{eq:ai_mapping}
\end{equation}
where $\mathbf{x}$ is an observation vector, $f_{\boldsymbol{\theta}}$ is a parametric model, typically a neural network, with parameters $\boldsymbol{\theta}$, and $\hat{\boldsymbol{\eta}}$ is the task output. In SatCom, $\mathbf{x}$ may contain in-phase and quadrature (IQ) samples, power spectral densities (PSDs) or spectrograms, SINR or CSI, array sample covariance matrices (SCMs), ephemeris-derived geometry, beam configurations, or occupancy histories. The output $\hat{\boldsymbol{\eta}}$ is a binary decision in detection; a class label or parameter vector (bandwidth, center frequency, sweep rate) in characterization; a DOA or position in localization; a forecast or proactive choice of channel, satellite, or beam in avoidance; and continuous controls, such as beamforming weights or power, in mitigation. When $\hat{\boldsymbol{\eta}}$ is an action that alters future observations, the problem becomes sequential. The learning paradigm is thus set by the information available to fit $\boldsymbol{\theta}$ (labels, unlabeled data, or a reward), not by the lifecycle phase; accordingly, AI methods in this survey are reviewed by \emph{the interference-management function they perform}, rather than treated as a separate management phase.

\subsubsection{Learning Paradigms} The main learning paradigms are listed below, each defined by its source of supervision,

\noindent 
\textbf{Supervised learning (SL)} uses labeled observations to train regressors or classifiers~\cite{daoud2023based}. Its main limitations are the expense of obtaining representative interference labels, class imbalance, and performance degradation when the deployed conditions differ from those represented during training.

\noindent 
\textbf{Unsupervised learning (USL)} seeks structure without requiring labels for every interference category. A particularly relevant approach is one-class anomaly detection, where an autoencoder (AE) is trained on nominal, interference-free observations and a large reconstruction error is interpreted as evidence of a deviation~\cite{Saifaldawla2024GenAI}. Although such methods do not require labeled examples of all interfering signals, they still require sufficiently representative nominal observations and threshold calibration across various operating conditions.

\noindent 
\textbf{Semi- and self-supervised learning:} Semi-supervised learning (SSL) combines a small labeled set with a large unlabeled set to solve a given task; for example, Agon pre-trains on unlabeled interference data and then fine-tunes on a few labeled samples~\cite{Yang2026Agon}. Self-supervised learning needs no labels at all. It derives its training targets from the observations themselves, for example by reconstructing masked samples, predicting future samples, or contrasting augmented views of the same signal~\cite{chen2020simclr}. For SatCom interference management, these approaches offer a way to pre-train signal encoders on large volumes of unlabeled data and then fine-tune them with the few labels available for each task. This is a methodological opportunity, not evidence that any particular objective is already reliable across satellite environments.  

\noindent 
\textbf{Reinforcement learning (RL)} addresses sequential interference management decisions through an agent that observes a state $s_t$, chooses an action $a_t$, receives a reward $r_t$, and updates its policy $\pi_{\boldsymbol{\theta}}(a_t\mid s_t)$. States can encode measured or predicted interference, channel conditions, satellite visibility, and traffic; actions may select channels, transmission power, beam configurations, or serving satellites. Deep RL (DRL) uses neural networks to represent policies or value functions, enabling decisions in large state/action spaces. DRL has been investigated for resource management, channel/power selection~\cite{yu2022based}, and handover~\cite{wang2021deep}, among others. Crucially, a reward penalty alone does not ensure compliance with a hard interference limit; admissible-action constraints, safe control, or an independently verified regulatory feasibility layer are needed when protection requirements must be met.

\noindent 
\textbf{Federated learning (FL)} enables multiple satellites, GWs, or UTs to update a shared model using local observations, while exchanging model updates instead of centralizing the underlying measurements. FL is attractive when interference observations are geographically distributed and/or privacy-sensitive, as illustrated by collaborative beamforming~\cite{Saifaldawla2026FedSatBF}. However, non-independent and identically distributed (non-IID) data, intermittent connectivity, communication overhead, and stale updates can constrain practical deployment.

\subsubsection{Model Architectures and Generative Models} \emph{Model architecture} determines how observations are processed; for example, convolutional neural networks (CNNs) capture time--frequency features~\cite{daoud2023based}, and recurrent networks, including long short-term memory models (LSTMs), are suitable for sequence-dependent predictions~\cite{pellaco2019spectrum}. Attention-based architectures can learn dependencies across signal samples or antenna measurements~\cite{Saifaldawla2024GenAI, Saifaldawla2025attention}. State-space architectures have likewise been investigated for NGSO terminal-side beamforming using limited array snapshots~\cite{saifaldawla2025smartut}. At the hardware level, spiking neural networks (SNNs) have been explored for energy-efficient on-board interference classification, highlighting that inference energy and latency can be as important as prediction accuracy~\cite{Eappen2025NeuromorphicInterference}. \emph{Generative AI (GenAI)} models (e.g., variational autoencoders (VAEs), generative adversarial networks (GANs), and diffusion models) can augment rare interference data or reconstruct corrupted waveforms, as in diffusion-based signal recovery for coexisting satellite and TNs~\cite{adam2024diffusion}. Moreover, large language models (LLMs) have been discussed for higher-layer spectrum orchestration~\cite{10813004}, but they need independent physical and regulatory validation.

\section{Taxonomy of SatCom Interference Management} 
\label{Sec_taxonomy}
Interference management in SatCom is assembled from complementary strategies acting at different or overlapping layers. Here, we classify each strategy by four orthogonal decisions, i.e., \circled{1}~\textbf{Who} acts, \circled{2}~\textbf{When} it acts relative to the interference event, \circled{3}~\textbf{Where} it executes, and \circled{4}~\textbf{How} it is realized, collectively the \textbf{W$^{3}$H taxonomy}.

\subsection{Who: Management Responsibility}
\noindent
\textbf{Source-based Management (S)} is when the interferer limits its own effect on other systems (e.g., through frequency selection, power control~(PC), or transmit beamforming). This is the most efficient point of intervention, but it requires an operator that is cooperative or obliged by regulation.

\noindent
\textbf{Victim-based Management (V)} is when the affected system protects itself (e.g., through detection, spatial mitigation, spectral or temporal excision such as filtering of narrowband interference, or robust modulation and coding). It is the only protection against non-cooperative sources such as jammers, and its cost falls on the victim system.
 
\noindent
\textbf{Coordinated Management (C)} is when systems act jointly through a central allocator, negotiation, shared databases, or markets; regulation (Section~\ref{Sec_regulation}) is coordinated by construction. It achieves outcomes neither party can reach alone, at the cost of information exchange between competitors.

\subsection{When: Timing Relative to the Interference Event}

\noindent
\textbf{Proactive Strategies (P)} usually act before harmful interference occurs, and therefore depend on the event being predictable, whether from regulation, orbital geometry, spectrum sensing, or historical occupancy. They are, however, too slow to handle unexpected or fast-varying interference. Post-event actions are also proactive, since they protect against the \emph{next} event and rely on accumulated knowledge (e.g., an exclusion plan built from an earlier geolocation result).

\noindent
\textbf{Reactive Strategies (R)} are usually triggered by observed interference and operate predominantly at the physical layer through signal processing: detection, analysis (classification, localization), and real-time mitigation, because they act on the interference actually present rather than on a prediction of it.

\subsection{Where: Implementation Segment}

\noindent
\textbf{On-board management (B)} is execution entirely in the space segment, by one satellite or by several satellites cooperating over ISLs, covering on-board processing, precoding, receive interference suppression, cooperative reception, and real-time resource allocation. Proximity to the receiver gives the shortest response time and removes any dependence on the feeder link. Payload computation, power, thermal budget, and radiation tolerance bound what can be implemented; software updates are slow, and multi-satellite cooperation adds capacity and synchronization requirements.

\noindent
\textbf{On-ground management (G)} is execution entirely in ground infrastructure, by one or several GWs, teleports, TT\&C or monitoring stations, or terrestrial BSs, including coordination among base stations. Ground nodes impose no meaningful limit on computation and provide long-term archives and free algorithm updates; when they act on a satellite link through a transparent payload, the feeder-link round trip restricts them to decisions that remain valid over that interval.

\noindent
\textbf{On-user management (U)} is execution entirely in the user segment, by one or several terminals, e.g., ESs, ESIMs, UTs, UE, covering terminal-side detection, beamforming, and signal recovery. Terminals act on the interference they individually experience, which matters because their exposure is generally higher than that of gateways~\cite{tonkin2018newspace}, and they act without coordination overhead. Capability varies enormously across the terminal types, and any solution must scale to millions of independent devices.

\noindent
\textbf{Network-level management (N)} is execution that spans nodes of different segments, each of which performs part of the technique (e.g., geolocation, resource management, handover, rerouting, and federated learning), or a network control center (NCC), planning tool, spectrum database, or regulator applies a decision to several segments (e.g., a frequency plan, an exclusion angle, a satellite selection). Pre-assessment and planning studies are thus coded N, since their output applies to the whole system rather than to the station that computes it. Such execution has the widest view of the system, at the cost of signaling and information exchange between segments or operators.

\subsection{How: Technological Realization}

\noindent
\textbf{Traditional Techniques (T)} are model-based methods with analytically characterized behavior, drawn from signal processing, resource management, and antenna design.  

\noindent
\textbf{AI-based Techniques (AI)} are methods in which the mapping from observation to decision is learned from data rather than derived, spanning supervised, unsupervised, and reinforcement learning as well as GenAI models. They address problems where the underlying model is unavailable, intractable, or too slow, and substitute empirical performance for analytical guarantees.

\noindent
\textbf{Hybrid Techniques (TAI)} are methods where learning is embedded in a model-based structure (learned parameter tuning, physics-informed networks, deep unfolding, learned/model-based cascades), keeping the interpretable skeleton of the traditional method.

\vspace{0.5cm} \noindent \textbf{\textsc{{Reading the Survey Through W$^{3}$H}}} 

The taxonomy classifies how a technique manages the interference \emph{event}, not how the contribution was validated: an ephemeris-driven decision is proactive, and \emph{Where} refers to the segment that would execute the technique in operation; a simulated on-board strategy is classified B, not G. Next, we tag every technique in Sections~\ref{Sec_avoidance}--\ref{Sec_mitigation} with a compact string; e.g., V-R-B-AI denotes a victim-side, reactive, on-board, AI-based technique. Three boundary rules govern each technique:
\begin{itemize}
    \item \textbf{R1:} an action triggered by \emph{predicted} geometry (e.g., ephemeris, forecast) before harmful interference is \emph{avoidance}; the same actuator triggered by \emph{measured} interference, estimated CSI, or observed SINR degradation is \emph{mitigation}; beamforming, power control, and handover therefore can appear in both phases.
    \item \textbf{R2:} planning-stage interference modeling and feasibility assessment (stochastic geometry, coexistence studies) belong to avoidance pre-assessment, whereas post-detection characterization belongs to analysis.
    \item \textbf{R3:} regulatory mechanisms are classified C-P-N-T and are treated once, in Section~\ref{Sec_regulation}.
\end{itemize}

\section{Satellite Interference Regulatory Frameworks} 
\label{Sec_regulation}

The development and operation of satellite communication systems are governed by a combination of regulatory and technical standardization frameworks. In W$^{3}$H terms, regulation is coordinated, proactive, network-level, and traditional (C-P-N-T, rule R3), and it defines the protection targets that the avoidance and mitigation techniques of Sections~\ref{Sec_avoidance} and~\ref{Sec_mitigation} must eventually satisfy.  

\subsection{General SatCom Coexistence Policies} 

At the global level, the ITU is responsible for spectrum allocation, orbital resource management, and the definition of international coexistence rules, i.e., radio regulations, to ensure fair and interference-limited access among telecommunication systems~\cite{ITU_RR_2024}. For instance, Article 22 of the RR~\cite{ITU_RR_2024} enforces equivalent power flux-density (EPFD) limits to protect GSO systems from harmful interference generated by NGSO constellations. The WRC, held every three to four years, revises these rules; at WRC-23, NGSO operators, including Amazon and SpaceX, requested increased flexibility in the EPFD limits to accommodate their evolving systems~\cite{ITU_WRC23_2023}. In parallel, technical standardization bodies, such as the 3GPP, provide a common technological foundation for NTN deployment; they actively discuss the architectures, protocols, and system integration of NTNs (including SatCom) within 5G and beyond standards through a series of technical specifications (TS) and technical reports (TR)~\cite{3GPP21818, 3GPP21919}.  

At the national level, regulatory authorities such as the U.S. FCC implement and enforce licensing procedures, spectrum sharing policies that complement ITU methodologies, and operational constraints, which strongly influence the deployment and configuration of large NGSO constellations. Examples include the authorization of satellite operators to access specific frequency bands and orbital resources (e.g., Starlink~\cite{Wiltshire2020}); the volume of such filings has been growing sharply over the past decade~\cite{Lagunas2024}. While these regulatory and standardization frameworks are essential for spectrum governance, system interoperability, and large-scale deployment, they remain policy-driven, and it is unclear whether current regulatory safeguards and technical solutions together ensure reliable coexistence under realistic operating conditions~\cite{Jalali2022radio, Braun19, tonkin2018newspace}. 

Between GSO networks, interference management has long been settled by regulations. Frequency assignments are coordinated under Article~9 on a first-come, first-served basis, with Appendix~8 deciding whether coordination is required, i.e., whether the apparent increase in the victim's noise temperature ($\Delta T/T$) exceeds a predefined threshold, conventionally $\Delta T/T = 6\%$, which also corresponds to an interference-to-noise ratio (INR) of about $-12.2$~dB~\cite{ITU_RR_2024}. Orbital spacing between adjacent GSO satellites, off-axis equivalent isotropically radiated power (EIRP) density limits, and earth-station reference patterns complete the picture, so that GSO--GSO interference is managed almost entirely at the planning stage. The difficulty with NGSO systems is that none of these quantities is static, which is why the regimes below rely on statistical masks and service-level criteria rather than on a single coordination calculation.

Co-channel limits are complemented by limits on unwanted emissions outside the necessary bandwidth, which govern adjacent-band interference; RR Appendix~3 sets maximum spurious-domain emission levels~\cite{ITU_RR_2024}, and Recommendation ITU-R SM.1541 defines OOB domain masks~\cite{ITU_R_SM1541}. Passive services are entering the same machinery; WRC-27 agenda item~1.16, under Resolution~681 (WRC-23), studies the protection of radio astronomy in specific radio quiet zones and in globally allocated radio astronomy bands from \emph{aggregate} interference caused by the unwanted emissions of multiple NGSO systems. While the mitigation techniques used by radio astronomy itself fall outside the scope of this survey, an aggregate limit adopted for this passive service would extend the aggregation logic of Article~22 and Resolution~76 beyond the protection of GSO networks.

\subsection{NGSO--GSO Coexistence Policies} 
\label{subsec:reg_gso_ngso}

Among the coexistence rules outlined above, those governing GSO--NGSO sharing are the most mature and the most contested. Under No.~22.2 of the RR, NGSO systems in the FSS shall not cause \emph{unacceptable} interference to, nor claim protection from, GSO FSS and BSS networks~\cite{ITU_RR_2024}. In parts of the C, Ku, and Ka bands, the NGSO obligation is quantified through the EPFD limits of Article~22, which an NGSO system must meet unilaterally, regardless of the actual GSO deployment (Table~\ref{tab:reg_bands}). 

The EPFD extends the power flux-density (PFD) of a single satellite, $\mathrm{EIRP}/(4\pi d^2)$, to the aggregate interference produced by all co-frequency transmitters of an NGSO system at a GSO receiver, with each contribution weighted by the relative gain of the GSO antenna in its direction~\cite{Jalali2022radio, jalali2023ojvt}. EPFD-down applies when the transmitters are NGSO satellites and the receiver is a GSO ES, and EPFD-up applies when the transmitters are NGSO ESs and the receiver is a GSO satellite. Following~\cite{ITU_RR_2024},
\begin{equation}
\label{eq:epfd}
\mathrm{EPFD} = 10\log_{10}\!\left[\sum_{i=1}^{N_a} 10^{P_i/10}\,\frac{G_{t}(\theta_i)}{4\pi d_i^{2}}\,\frac{G_{r}(\varphi_i)}{G_{r,\max}}\right],
\end{equation}
where $N_a$ is the number of NGSO ESs visible from the GSO receiver and $P_i$ is the radio-frequency (RF) power (dBW) at the antenna input of the $i$-th station in the reference bandwidth. The $i$-th station has transmit gain $G_t(\theta_i)$ toward the GSO receiver and lies at distance $d_i$ from it. The GSO antenna has receive gain $G_r(\varphi_i)$ toward that station and maximum gain $G_{r,\max}$, and all gains are linear ratios. EPFD is expressed in dB(W/m$^2$) in the reference bandwidth, e.g., 40~kHz in the Ku band and 40~kHz and 1~MHz in the Ka band. 

Since the NGSO satellites move, the EPFD varies over time and is evaluated statistically. In the time-simulation methodology of Rec.~ITU-R S.1503, which the ITU uses to examine NGSO filings, the EPFD is computed at each time step over the constellation period under a worst-case geometry~\cite{itu_res85, itu_s1503, Jalali2022radio}. Its complementary cumulative distribution function (CCDF) then gives the percentage of time during which the EPFD exceeds a given level. Article~22 specifies each limit as a set of EPFD levels, each with a maximum allowed percentage of time for being exceeded, and an NGSO system is compliant only if its CCDF stays below this curve. 

The limits were adopted at WRC-2000, and they are now questioned from both sides; \circled{1} NGSO operators argue that the limits, combined with conservative S.1503 assumptions such as worst-case satellite selection and reference ES antenna patterns, force their systems to operate well below the limits; in the FCC record, commenters estimated that NGSO systems may operate 5 to 13~dB below the short-term EPFD mask and that the reference patterns overstate side-lobe EPFD by 7.7~dB~\cite{fcc2026ro}; \circled{2} GSO operators, in turn, argue that the EPFD framework is the only strict bound on both peak and aggregate interference, that their networks were designed and launched on the expectation that the limits would remain, and that operator-led tests are no substitute for independent verification~\cite{fcc2026ro, Flor2026Emerging}.
 
In the Q/V bands, WRC-19 replaced EPFD limits with a performance-based criterion. NGSO interference may reduce the time-weighted average spectral efficiency of reference GSO links using adaptive coding and modulation (ACM) by at most 3\%, and it may increase by at most 3\% the time allowance of the signal-to-noise ratio (SNR) objective with the shortest percentage of time, a proxy for unavailability (single-entry criteria of Resolution~770)~\cite{itu_res769, itu_res770}. The aggregate interference impact of all NGSO systems in these bands is addressed separately by Resolution~769~\cite{itu_res769}.
 
\begin{table}[!t]
\centering
\caption{GSO--NGSO sharing regimes in the main FSS/BSS bands (exact band edges vary by ITU Region)~\cite{ITU_RR_2024, itu_res76, itu_res769, itu_res770}. s$\rightarrow$E: space-to-Earth (DL); E$\rightarrow$s: Earth-to-space (UL)}
\label{tab:reg_bands}
\begin{adjustbox}{width=0.99\columnwidth} 
\scriptsize
\renewcommand{\arraystretch}{1.15}
\begin{tabular}{|>{\raggedright\arraybackslash}p{0.6cm}|>{\raggedright\arraybackslash}p{3.3cm}|>{\raggedright\arraybackslash}p{3.3cm}|}
\hline
\textbf{Band} & \textbf{Frequency range [GHz]} & \textbf{EPFD-based GSO protection} \\
\hline
\multirow{2}{=}{C} & 3.7--4.2 (s$\rightarrow$E) & EPFD-down \\ \cline{2-3}
   & 5.925--6.725 (E$\rightarrow$s) & EPFD-up \\ \hline
\multirow{2}{=}{Ku} & 10.7--12.75 (s$\rightarrow$E) & EPFD-down\\ \cline{2-3}
   & 12.75--13.25, 13.75--14.5 (E$\rightarrow$s) & EPFD-up \\ \hline
\multirow{4}{=}{Ka} & 17.8--18.6, 19.7--20.2 (s$\rightarrow$E) & EPFD-down \\ \cline{2-3}
   & 17.3--17.7 (s$\rightarrow$E, Region~2) & EPFD-down (since WRC-23) \\ \cline{2-3}
   & 27.5--28.6, 29.5--30 (E$\rightarrow$s) & EPFD-up \\ \cline{2-3}
   & 18.8--19.3, 28.6--29.1 & No EPFD limits; coordination \\ \hline
   Q/V & 37.5--42.5 (s$\rightarrow$E); \par 47.2--50.2, 50.4--51.4 (E$\rightarrow$s) & No EPFD limits; coordination  (since WRC-19) \\ \hline
\end{tabular}
\end{adjustbox}
\end{table}
 
Despite the NGSO operators' requests for more flexibility, WRC-23 retained the EPFD limits. It did not adopt a proposal to place their review on the WRC-27 agenda; instead, it invited ITU-R to study the Article~22 limits, including the aggregate ones, and to report the results to WRC-27 without regulatory consequences~\cite{ITU_WRC23_2023}. Any revision of the limits will therefore require an agenda item at a later conference. WRC-23 also extended the EPFD regime to the new 17.3--17.7~GHz FSS downlink allocation in Region~2. WRC-27 will take up related coexistence issues, such as ESIMs in the Q/V bands, NGSO gateways in 51.4--52.4~GHz, and D2D mobile-satellite connectivity~\cite{ITU_WRC23_2023}.
 
At the national level, the FCC has moved from complementing the ITU methodology to departing from it. In April 2026, it made performance-based GSO protection an alternative to EPFD compliance in the U.S. 10.7--12.7, 17.3--18.6, and 19.7--20.2~GHz bands, with good-faith coordination between NGSO and GSO operators as the first step (effective 13 July 2026). When coordination fails, default criteria apply to protect GSO networks~\cite{fcc2026ro}: \circled{1} for GSO links using ACM, at most 3\% degraded throughput, as in the Q/V bands, and at most a 0.1\% absolute increase in unavailability; \circled{2} for non-ACM GSO links, INR $\le -10.5$~dB for 80\% of the time; \circled{3} a minimum $3^\circ$ GSO arc avoidance angle. No aggregate limit is imposed, and the ITU EPFD obligations of U.S.-licensed systems are unchanged~\cite{fcc2026ro }. Field measurements with an operational LEO system supported the change, although GSO operators contested how representative they were (e.g., Ku band only, without a full year of rain fade data). As a result, the regime is now fragmented: the same constellation must satisfy EPFD limits for its ITU filing and in most countries, but may instead meet service-based criteria in parts of the Ku and Ka bands in the United States.
 
Overall, GSO--NGSO regulation is moving from static EPFD limits verified before launch toward service-based criteria negotiated between operators. Several regulatory issues remain open. Aggregate interference into GSO networks from multiple NGSO systems is only loosely controlled: Resolution~76 relies on consultation among operators~\cite{itu_res76}, and the FCC framework sets no aggregate limit. Compliance is still verified mainly before launch, so interference monitoring and AI-based detection are needed to verify it during operation~\cite{Flor2026Emerging}. Finally, constellations that serve many countries must now operate under different criteria in different regions.

\subsection{NGSO Inter-constellation Coexistence Policies}

Unlike legacy GSO systems, NGSO satellites move rapidly, so link geometries, and hence interference conditions, change continuously~\cite{ozturk2024comparative}. Interference also depends on which beams are active and at what power, and these follow traffic demand, which varies in time and space and is far less predictable than orbital motion. Furthermore, NGSO--NGSO in-line events multiply combinatorially with constellation size~\cite{Braun19}. Consequently, interference management strategies must operate under stringent latency, scalability, and robustness constraints that exceed the capabilities of conventional approaches. 

At the ITU level, NGSO--NGSO coexistence rests on the Article 9 coordination procedures, which require good-faith bilateral coordination between operators but do not prescribe quantitative protection criteria between NGSO systems~\cite{ITU_RR_2024}. National regulators have moved to fill this gap. In the U.S., the FCC's 2017 NGSO FSS order organizes applicants into processing rounds and imposes a default \emph{band-splitting} mechanism: if coordination fails, the spectrum is divided equally among the systems whose in-line event exceeds a threshold increase in noise temperature, i.e., a 6\% $\Delta T/T$~\cite{FCC_17_122_2017}. In 2024, the Commission revised this framework~\cite{fcc2024sharing}. It retained processing rounds but limited band splitting to systems of the same round, and it added to good-faith coordination two computable thresholds that a later-round system must satisfy toward earlier-round systems: time-averaged throughput degradation within 3\%, and absolute increase in link unavailability within 0.4\%. This protection sunsets ten years after the first later-round authorization, so that first movers are not permanently entrenched. However, the Commission declined to add an aggregate cap on the combined interference of all later-round systems, so the criteria bind bilaterally rather than at the constellation-population level (Section~\ref{Sec_future_gaps}). Whether these criteria can be met without coordination is an open technical question; ephemeris-only look-aside has been evaluated against the 3\% criterion~\cite{lin2026limiting}, secondary satellite selection that enforces both criteria directly has been shown to outperform INR-based protection~\cite{min2026coexistence}, and dense-sky studies of up to fifteen Ka-band constellations question how long channelization remains effective~\cite{suilmann2021dense} (Section~\ref{Sec_avoidance}).

\subsection{NTNs--TNs Coexistence Policies} \label{sec:ntn_tn_policy}

The integration of satellite communications into the 5G ecosystem has further strengthened the need for harmonized regulatory frameworks. Following the 3GPP NTN studies~\cite{3GPP38811,3GPP38821}, Release~17 introduced normative NTN support so that satellite systems can complement TN cellular infrastructure using NR. In time-division duplexing (TDD) bands, long and location-dependent delays prevent an NTN from aligning its uplink and downlink with the TN frame across its footprint, which creates cross-link interference; 3GPP has therefore specified NTN operation only in paired frequency-division duplexing (FDD) bands: n250--n256 in the L/S bands, and Ku/Ka-band pairs such as n510--n512~\cite{3GPP38101_5}. Satellite and terrestrial operators are therefore increasingly expected to operate within coordinated regulatory and standardization frameworks.  

The D2D satellite services extend satellite connectivity directly to conventional handsets in spectrum allocated to terrestrial mobile services; accommodating both NTN and TN systems within existing allocation frameworks requires flexible spectrum policies and international coordination~\cite{10769081}. In the U.S., the supplemental coverage from space (SCS) framework adopted by the FCC in 2024 caps the aggregate out-of-band PFD of SCS space stations at $-120$~dBW/m$^2$/MHz, measured 1.5~m above ground~\cite{FCC2024_28}; a 2025 waiver relaxed this cap to $-110.6$~dBW/m$^2$/MHz for one operator in the 5~MHz segments adjacent to its DL, on condition that it mitigates any interference to TN licensees~\cite{FCC2025_197}. Beyond D2D, the FCC opened 12.7--13.25~GHz to NGSO FSS downlinks in 2026 while ``grandfathering'' the terrestrial fixed and broadcast-auxiliary incumbents, whose co-primary protection expires ten years after the rules take effect~\cite{FCC2026_65}.

Internationally, RR Article~21 protects terrestrial services in shared bands by limiting the PFD that a space station may produce at the Earth's surface as a function of the angle of arrival~\cite{ITU_RR_2024}. WRC-27 agenda item~1.13 (Resolution~253 (WRC-23)) studies MSS direct connectivity to International Mobile Telecommunications (IMT) user equipment between 694/698~MHz and 2.7~GHz~\cite{ITU_WRC23_2023}, and EU spectrum pathways for D2D are expected to extend beyond a single conference cycle~\cite{Hussein2025D2D_EU}. Technical feasibility studies of candidate D2D bands indicate that the room left by incumbent mobile-satellite systems can be much smaller than D2D roadmaps assume~\cite{pastukh2023challenges}. 

\section{Interference Avoidance Techniques} 
\label{Sec_avoidance}

Avoidance comprises \emph{proactive} strategies that act \emph{before} interference occurs. We organize it into two families: A) design-time choices fixed before deployment, and B) run-time decisions taken from predicted geometry during operation.

\subsection{Pre-assessment and Planning} \label{sec:avoid_planning}

\subsubsection{Pre-assessment Frameworks} These frameworks evaluate and benchmark candidate strategies offline, at the planning stage, so that operators can decide which interference management options, if any, to pursue.
 
Huang et al.~\cite{huang2023ultra} analyzed the CFI from NGSO mega-constellations to GSO ESs, considering the case where NGSO and GSO ESs are co-located. They reported that interference severity varied substantially with ES location, driven by how the number of visible satellites shapes the angular separation between NGSO main lobes and the GSO station boresight. \"Ozt\"urk et al.~\cite{ozturk2024comparative} carried out a comparative assessment of in-line interference mitigation techniques for NGSO downlinks interfering with GSO ESs, evaluating PC against spatial isolation-based link adaptation (SILA); SILA used the link bandwidth more efficiently than PC, and applying the two jointly reduced the exclusive angle by up to 8\% at 100~Mbps and 8.5\% at 200~Mbps, depending on the operational scenario. ITU-style link-by-link evaluation can take more than 30 h per ground station for a constellation of about 10,000 satellites, so Yang et al.~\cite{yang2026research } trained a Transformer surrogate on TLE-driven data that forecasts the INR that Starlink and OneWeb satellites cause at a GSO ES with a root-mean-square error (RMSE) of 0.45~dB at a 20~s horizon in 14.2~ms.

\subsubsection{Interference Risk Assessment} \label{sec:avoid_riskassess}

Tonkin and de Vries~\cite{tonkin2018newspace } assessed the risk of mutual CFI on the uplinks and downlinks between four NGSO constellations operating in Ka-band (LeoSat, O3b, OneWeb's MEO, and Telesat) and three in V-band (OneWeb's MEO, SpaceX, and Telesat); they analyzed the percentage degradation in throughput relative to a fixed reference value, $\%\mathrm{DTp}=100(1-R/R_{\mathrm{ref}})$, where $R$ is the throughput at the prevailing SINR and $R_{\mathrm{ref}}$ the maximum throughput over the full channel bandwidth. They concluded that the interference risk in the Ka and V bands is low, even without mitigation; where mitigation is needed, ephemeris-only look-aside requires no coordination between operators and benefits large constellations, but it can harm small ones, so any such mitigation should eventually include coordination. Unlike EPFD, \%DTp describes service rather than power, but it is also expensive to verify. Braun et al.~\cite{Braun19} applied the same lens to the Ku-band downlink, where eight FCC-filed NGSO systems interfere with each other's ESs and with the ESs of nine GSO satellites; the median degradation reached 27\% without mitigation, a single high-power system dominated it, and GSO protection by the NGSO systems lowered it to 11\%. Suilmann et al.~\cite{suilmann2021dense} scaled the study to fifteen Ka-band constellations from FCC filings, evaluating the downlink CFI each NGSO system causes at the others' GWs, and found that look-aside no longer protects when many operators share a band and that the benefit of channelization diminishes as the system bandwidth grows.

Mendoza et al.~\cite{Mendoza2017} assessed the coexistence of a LEO small-satellite constellation with a GSO data relay system (DRS), using a dynamic constellation simulator to evaluate INR at both the GSO satellite and its ES over a month-long constellation simulation. Three radiation patterns compliant with Appendix~8 of the RR~\cite{ITU_RR_2024} were compared. The downlink case rarely exceeded the permitted interference threshold, whereas the uplink case, with the GSO satellite as victim, exceeded it in both level and duration unless the transmit pattern was narrowed. The dominant contribution to threshold exceedance came from LEO antenna sidelobes, which produce harmful interference at the ES even under spectrum-mask compliance. Hills et al.~\cite{hills2023sidelobe} showed that LEO antenna sidelobes can still cause unacceptable interference at GSO ESs even when their main beams are steered away, and derived the maximum sidelobe levels that current and future constellations must maintain. 

Pastukh et al.~\cite{pastukh2026direct} translated the prescribed noise rise that D2D satellite emissions cause at TN UEs and BSs into candidate PFD and EPFD limits and showed that the same interference level costs roughly three times more network throughput at the BS than at the UE, so that base-station (uplink) protection requires more stringent, direction-specific limits. Taha et al.~\cite{Taha2026PFD} derived receiver-specific references for cross-border D2D scenarios, aggregating satellite downlink contributions as PFD at the near-omnidirectional UE and weighting satellite-connected UE uplink contributions as EPFD by the directional BS pattern; at an INR of $-6$~dB, two co-channel constellations exceeded the 795~MHz downlink reference by 5.96~dB at the 99.9th percentile, whereas a single constellation with a 6~dB back-off kept a 0.80~dB margin, and the back-offs needed to protect terrestrial receivers did not preserve the D2D link budget under all modeled conditions. Aliaga-Torrens et al.~\cite{aliagatorrens2024modeling} showed that highly directional millimeter-wave (mmW) and terahertz (THz) beams limit inter-satellite cross-link interference in many, but not all, configurations. 
 
\subsubsection{Frequency Planning} 
\label{sec:avoid_freqplan}

In the GSO era, frequency planning was settled by coordination rather than research. What has revived it is the arrival of shared bands with a directional partner on the other side. Lee et al.~\cite{lee2021reverse} exploited exactly that: by swapping which of a paired band carries uplink and which carries DL, the highly directional base-station beam and the satellite beam end up pointing away from each other, converting a frequency problem into a geometric one and improving the NTN uplink SINR by 25--35~dB. Pastukh et al.~\cite{pastukh2023challenges} took a skeptical view of D2D in the L- and S-bands, simulating coexistence in the n255 and n256 bands with three incumbent MSS links (Omnispace, Lyra, and Inmarsat); the D2D satellite downlink substantially degraded the incumbent MSS terminals. Adjacent-band planning uses separation distance as the actuator; Liu et al.~\cite{liu2023interference} applied ITU-R P.452/P.2108 to 3.5~GHz 5G BSs next to a C-band FSS satellite ES and showed that the isolation needed between them falls from 1.5~km at 2~MHz frequency spacing to below 0.25~km beyond 40~MHz  (worst case). The planning question for the next decade is therefore not how to partition a band, but whether a band can be shared at all once one party is a mega-constellation.

\begin{table*}[!t]
\caption{Comparison of interference avoidance techniques (Pre-assessment and Planning).  }
\label{tab:avoidance_assessment_summary}
\begin{adjustbox}{width=2\columnwidth}
\centering
\scriptsize
\renewcommand{\arraystretch}{1.15}
\begin{tabular}{|c|p{2.9cm}|l|c|>{\arraybackslash}p{5.8cm}|>{\arraybackslash}p{3.9cm}|l|}
\hline
\textbf{Ref.} &
\textbf{Scenario(s)} &
\textbf{RFI type} &
\textbf{W$^{3}$H} &
\textbf{Proposed Method(s)} &
\textbf{KPI(s)} &
\textbf{Eval.} \\
\hline

\multicolumn{7}{|l|}{\lightBG \textit{Pre-assessment frameworks}} \\ \hline

\cite{huang2023ultra} & NGSO$_{\rm SAT}\rightarrow$GSO$_{\rm ES}$ & [DL] CFI & S-P-N-T & Visibility-screening-based interference modeling & CCDF of INR & [Ku] Sim$^{\dagger}$ \\ \hline

\cite{ozturk2024comparative} & NGSO$_{\rm SAT}\rightarrow$GSO$_{\rm ES}$ &  [DL] CFI & S-P-N-T & Benchmarking PC and SILA & Exclusive angle vs. Tx bit rates & [Ku] Sim \\
\hline

\cite{yang2026research} & NGSO$_{\rm SAT}\rightarrow$GSO$_{\rm ES}$ & [DL] CFI & S-P-N-TAI & Spatial feature mapping + temporal Transformer surrogate & RMSE of INR, recall, runtime & [Ku] Sim$^{\dagger}$ \\ \hline

\multicolumn{7}{|l|}{\lightBG \textit{Interference risk assessment}} \\
\hline

\cite{tonkin2018newspace} & NGSO$_{\rm UT}\leftrightarrow$NGSO$_{\rm SAT}$ & [DL/UL] CFI & C-P-N-T & Quantitative interference risk assessment & \%DTp & [Ka/V] Sim$^{\dagger}$ \\
\hline

\cite{Braun19} & NGSO$_{\rm SAT}\rightarrow$GSO/NGSO$_{\rm ES}$ & [DL] CFI & C-P-N-T & Multi-system Monte Carlo simulation  & Throughput degradation & [Ku] Sim$^{\dagger}$ \\ \hline

\cite{suilmann2021dense} & NGSO$_{\rm SAT}\rightarrow$NGSO$_{\rm GW}$ & [DL] CFI  & C-P-N-T & Monte Carlo simulation with 15 FCC-filed constellations & CCDF of throughput degradation & [Ka] Sim$^{\dagger}$ \\ 
\hline

\cite{Mendoza2017} & NGSO$_{\rm SAT}\rightarrow$GSO$_{\rm SAT/ES}$ & [DL/UL] CFI & S-P-N-T & Dynamic constellation simulation (NetSim, SGP4) & INR, PFD & [S] Sim \\
\hline

\cite{hills2023sidelobe} & NGSO$_{\rm SAT}\rightarrow$GSO$_{\rm ES}$ & [DL] CFI  & S-P-N-T & Maximum sidelobe levels for LEO constellations & Max. sidelobe level, EPFD & [Ku] Sim \\ \hline

\cite{pastukh2026direct} & NTN$_{\rm SAT}\rightarrow$TN$_{\rm UE/BS}$ & [DL] CFI & C-P-N-T & Monte Carlo network simulation + noise-rise to EPFD & Throughput loss, candidate PFD/EPFD &  [UHF/L/S] Sim \\ \hline

\cite{Taha2026PFD} & NTN$_{\rm SAT/UE}\rightarrow$TN$_{\rm UE/BS}$ & [DL/UL] CFI & C-P-N-T & Receiver-specific PFD (UE) and EPFD (BS) references & INR margin, D2D link budget & [UHF/L] Sim \\ \hline

\cite{aliagatorrens2024modeling} & NGSO$_{\rm SAT}\rightarrow$NGSO$_{\rm SAT}$ & [ISL] CFI  & S-P-N-T & Analytical directional-interference framework & SIR, SINR, capacity, interference PDF & [mmW/THz] Ana \\ \hline

\multicolumn{7}{|l|}{\lightBG \textit{Frequency planning}} \\
\hline

\cite{lee2021reverse} & TN$_{\rm BS/UE}\rightarrow$NTN$_{\rm SAT}$ & [UL] CFI & C-P-N-T & Reverse spectrum pairing mechanism & SINR  & [S] Sim \\
\hline

\cite{pastukh2023challenges} & NTN$_{\rm SAT}\rightarrow$MSS$_{\rm UT/ES}$ & [DL] CFI & C-P-N-T & Coexistence feasibility study & SINR distribution, $\Delta$T/T degradation &  [L/S] Sim$^{\dagger}$ \\ 
\hline

\cite{liu2023interference} & TN$_{\rm BS}\rightarrow$GSO$_{\rm ES}$ &  [DL] ACI & C-P-N-T & Deterministic ITU-R P.452/P.2108 isolation analysis & Isolation (protection) distance & [C] Ana \\ 
\hline

\end{tabular}
\end{adjustbox}
\end{table*}

\subsection{Operational Avoidance Approaches} 
\label{Sec_avoidance_B}
\subsubsection{Exclusion Angles, Zones, and Beam Pointing} 

Exclusion rules switch off, tilt, or re-point beams whenever the predicted geometry brings a victim too close to the interfering path. Li et al.~\cite{Li_OneWeb2021} recovered the parameters of OneWeb's progressive pitch strategy, which OneWeb had disclosed only as an intent, by minimizing an implementation cost subject to a $-12.2$~dB INR limit (ITU-R S.1432) at the victim GSO ES; the recovered schedule stays inactive above $30^\circ$ latitude, saturates the pitch at $10^\circ$, then removes beams progressively until all sixteen are off at the equator crossing. Compliance holds where an Earth-oriented baseline would breach the limit, but coverage gaps reach 20\% of the time at low latitudes unless six satellites per plane are added.   Peng et al.~\cite{peng2024interference} replaced the fixed separation angle that keeps Lightspeed downlinks from interfering with OneWeb ESs with a variable angle optimized with a whale optimization algorithm (WOA), which reduced the interference power and duration and raised the information rate compared with a fixed angle. Yin et al.~\cite{yin2021beam} combined a dynamic exclusion zone with genetic-algorithm beam pointing between Starlink satellites and OneWeb ESs and reached up to 98.5\% service availability over 72~h, and Jalali et al.~\cite{jalali2023ojvt} jointly controlled NGSO satellite power and tilt under EPFD masks that protect GSO ESs, raising the demand satisfaction of the most constrained satellite by 47\% near the equator, although strict EPFD limits still prevented satisfaction. Guo et al.~\cite{Guo2023An} likewise steered the sidelobe nulls of a OneWeb UT toward the predicted Starlink satellites and kept the signal-to-interference ratios (SIR) above 27~dB for 95\% of the time.

\subsubsection{Cognitive Radio and Dynamic Spectrum Access}
 
Cognitive techniques sense or query spectrum occupancy and select interference-free resources in advance. Sharma et al.~\cite{Sharma2012Satellite} established the cognitive-SatCom framing, modeling the interference from terrestrial BSs into GSO ESs at C band for hybrid and dual satellite systems and mapping which cognitive technique (underlay, overlay, database, sensing) suits which scenario. Their interference model showed that GSO ESs near the poles, at low elevation angles, receive more interference from terrestrial BSs than ESs near the equator, and that database and sensing techniques suit high-interference regions, whereas underlay techniques suffice elsewhere. Dimc et al.~\cite{Dimc15} recorded real Thuraya transmissions in the L band, handset UL with log-periodic antennas and satellite DL with a parabolic dish, so that terrestrial secondary users could detect them and refrain from transmitting (detect-and-avoid). Because a 23-dBm handset 10~km away arrives at about $-93$~dBm, sensing must work near the noise floor. Comparing receiver operating characteristics (ROC), they found energy detection the cheapest but the weakest at low SNR, cyclostationary detection more robust at low SNR at a higher computational cost, and the strip spectral correlation algorithm (SSCA) the most efficient but requiring a priori information.  

Nguyen-Kha et al.~\cite{NguyenKha2026} drove long-term spectrum sharing from a digital twin (DT) built on a 3D city map and real traffic, and refined it with short-term real-time resource decisions to reduce the congestion of an integrated satellite--terrestrial network (ISTN), in which the NGSO and terrestrial links interfere with each other in the downlink. Yu et al.~\cite{yu2022based} formulated joint channel selection and transmit-PC for a secondary NGSO sharing GSO spectrum as a sequential decision problem and solved it with a double deep Q-network (DQN) because the spectrum-sensing information is imperfect, maximizing long-term secondary throughput subject to the primary's interference constraint\footnote{While its trigger is a measured observation rather than a prediction, the contribution is an access paradigm rather than an interference response.}. Ni et al.~\cite{ni2026aided} used an LLM as a ``spectrum orchestration brain'' that combines spectrum-hole sensing at the NGSO UT with LLM-aided allocation and an analytical outage model for the CFI from neighboring satellites, establishing dynamic service-to-strategy generation. Zeeshan et al.~\cite{zeeshan2026enhanced} reported 7.2\% higher throughput and 22.4\% lower mean interference power with LLM-enhanced spectrum management of the mutual interference between NTN and TN than the best DRL baseline, with decisions in under 500~ms.

\subsubsection{Interference-Aware Power Control}
\label{sec:avoid_power}

{Power control whose levels follow from the geometry, the range, or an interference model is also decided before the interference occurs (rule \textbf{R1}); schemes driven by feedback or estimated CSI are reviewed in Section~\ref{sec:power_control}.} In most power allocation formulations, the source system maximizes its own rate subject to a maximum transmit power and a maximum interference level at each protected receiver, where the interference depends on the off-axis antenna gains. Therefore, exclusion zones and PC represent the two extreme cases of the same constraint. The first case provides strong protection at the expense of the NGSO service availability, while the second case keeps the links active with reduced power{; both are treated under one EPFD constraint in~\cite{jalali2023ojvt}}.

Sharma et al.~\cite{Sharma2016InLine} studied the in-line interference between an O3b MEO link and a GSO link, where the MEO satellite minimizes its DL power and its ES maximizes its uplink rate, both subject to a maximum interference level at the GSO receiver; for a $-170$~dBW threshold, the uplink could not close within about $\pm2.5^\circ$ of the in-line position, which motivates switching or handover there. Pourmoghadas et al.~\cite{Pourmoghadas2017IJSCN} compared range-based, traffic-aware, and cognitive PC for an O3b satellite that interferes with a GSO ES. Range-based PC, based on ITU-R S.1325-3, saves about half of the power but can exceed the threshold, whereas cognitive PC keeps the interference below it and {suggested handing} over the link to another NGSO satellite when no feasible power exists. Ding et al.~\cite{Ding2022ChinaComm} first identified the LEO beams that interfere with GSO ESs, then switched off idle interfering beams or reassigned affected users to alternative LEO satellites, and finally used a DQN-based algorithm to allocate the transmit powers of the GSO satellite and the remaining active LEO beams. Lagunas et al.~\cite{Lagunas2020Access} considered 5G BSs that interfere with C-band FSS ESs. Switching off the most harmful BSs required 202 of the 1,135 BSs to be switched off in one configuration{ (saturation criterion of the low-noise block downconverter (LNB) with a 25~dB margin)}, whereas a graded back-off of 10--25~dB reduced this number to 98 at the cost of 120 BSs operating with reduced power, illustrating the trade-off between exclusion zones and power control.

\begin{table*}
\caption{Comparison of interference avoidance techniques (Operational Avoidance Approaches). }
\label{tab:avoidance_operational_summary}
\begin{adjustbox}{width=2\columnwidth}
\centering
\scriptsize
\renewcommand{\arraystretch}{1.15}
\begin{tabular}{|c|>{\arraybackslash}p{2.6cm}|l|c|>{\arraybackslash}p{5.8cm}|>{\arraybackslash}p{4.3cm}|l|}
\hline
\textbf{Ref.} &
\textbf{Scenario(s)} &
\textbf{RFI type} &
\textbf{W$^{3}$H} &
\textbf{Proposed Method(s)} &
\textbf{KPI(s)} &
\textbf{Eval.} \\
\hline

\multicolumn{7}{|l|}{\lightBG \textit{Exclusion Angles, Zones, and Beam Pointing}} \\
\hline

\cite{Li_OneWeb2021} & NGSO$_{\rm SAT}\rightarrow$GSO$_{\rm ES}$ & [DL] CFI & S-P-B-T & Latitude-scheduled pitch + beam switch-off & EPFD compliance; INR, no-service time & [Ku]  Ana+Sim$^{\dagger}$ \\
\hline

\cite{peng2024interference} & NGSO$_{\rm SAT}\rightarrow$NGSO$_{\rm ES}$ & [DL] CFI & S-P-N-T & Variable separation angle via WOA & Interference power and time & [Ka] Sim$^{\dagger}$ \\ \hline

\cite{yin2021beam} & NGSO$_{\rm SAT}\rightarrow$NGSO$_{\rm ES}$ & [DL] CFI  & S-P-B-T & Dynamic exclusion zone + beam pointing & Available time, SINR &  [Ku/Ka] Sim$^{\dagger}$ \\ \hline

\cite{jalali2023ojvt} & NGSO$_{\rm SAT}\rightarrow$GSO$_{\rm ES}$ & [DL] CFI & S-P-B-T & Joint power and tilt control under EPFD masks & EPFD, demand satisfaction &  [Ka]  Sim \\ \hline

\cite{Guo2023An} & NGSO$_{\rm SAT}\rightarrow$NGSO$_{\rm UT}$ & [DL] CFI & V-P-U-T &  Sidelobe nulls set from predicted satellite positions & SIR time statistics &  [Ku] Sim \\ \hline

\multicolumn{7}{|l|}{\lightBG \textit{Cognitive Radio and Spectrum Access}} \\
\hline

\cite{Sharma2012Satellite} & TN$_{\rm BS}\rightarrow$GSO$_{\rm ES}$ & [DL] CFI & C-P-N-T &  Interference modeling + CR technique selection & Interference level & [C] Sim \\
\hline

\cite{Dimc15} & TN$_{\rm UE}\rightarrow$GSO$_{\rm SAT/ES}$ & [DL/UL] CFI & S-P-U-T & Spectrum sensing techniques selection & PoD (spectrum domain), ROC & [L] Real  \\ \hline

\cite{NguyenKha2026} & NGSO$\leftrightarrow$TN & [DL] CFI  & C-P-N-T & Digital-twin-aided dynamic spectrum sharing framework & Congestion, served demand &  [C] Sim$^{\dagger}$ \\ \hline

\cite{yu2022based} & NGSO$_{\rm SAT}\rightarrow$GSO$_{\rm ES}$ & [DL/UL] CFI & S-P-B-AI & Double-DQN joint channel and power selection & Long-term throughput & [--] Sim \\
\hline

\cite{ni2026aided} & NGSO$_{\rm SAT}\rightarrow$NGSO$_{\rm UT}$ & [DL] CFI & V-P-N-TAI & Spectrum-hole sensing + LLM resource allocation & Throughput and delays, Outage probability & [C/X] Ana+Sim \\ \hline

\cite{zeeshan2026enhanced} & NTN$\leftrightarrow$TN & [DL/UL] CFI & C-P-N-TAI & LLM-enhanced multi-objective spectrum management & Throughput, interference power &  [Ku/Ka] Sim \\ \hline

\multicolumn{7}{|l|}{\lightBG \textit{{Interference-Aware Power Control}}} \\
\hline

{\cite{Sharma2016InLine}} & {NGSO$\rightarrow$GSO} & [DL/UL] {CFI } & {S-P-N-T} & {DL power minimization and UL rate maximization} & {SINR, rate, capacity} & {[Ka] Ana+Sim} \\ \hline

{\cite{Pourmoghadas2017IJSCN}} & {NGSO$_{\rm SAT}\rightarrow$GSO$_{\rm ES}$} & [DL] {CFI } & {S-P-B-T} & {Range-based, traffic-aware, and cognitive PC} & {EIRP, INR, inter-site distance} & {[Ka] Ana+Sim} \\ \hline

{\cite{Ding2022ChinaComm}} & {NGSO$_{\rm SAT}\rightarrow$GSO$_{\rm ES}$} & [DL] {CFI } & {C-P-N-TAI} & {DQN-aided GSO/LEO power allocation} & {GSO-user SINR, outage} & {[Ka] Ana+Sim} \\ \hline

{\cite{Lagunas2020Access}} & {TN$_{\rm BS}\rightarrow$GSO$_{\rm ES}$} & [DL] {CFI, ACI } & {S-P-N-T} & {BS switch-off and graded power back-off} & {Aggregate INR, affected BSs} & {[C] Sim} \\ \hline

\multicolumn{7}{|l|}{\lightBG \textit{Proactive Transmit Beamforming and Precoding}} \\
\hline

{\cite{Sharma2013CROWNCOM }} & {TN$_{\rm BS}\rightarrow$GSO$_{\rm ES}$} & [DL] {CFI } & {S-P-G-T} & {LCMV transmit beamforming with angular protection} & {TN user SINR and rate} & {[C] Sim} \\ \hline

{\cite{Kang2024ICC}} & {TN$_{\rm BS}\rightarrow$NGSO$_{\rm SAT}$} & [UL] {CFI } & {S-P-G-T} & {Ephemeris-driven LoS null steering at the BS} & {Satellite INR, TN SNR loss} & {[Ku] Sim$^{\dagger}$} \\ \hline

{\cite{cao2025interference}} & {NGSO$_{\rm SAT}\rightarrow$TN$_{\rm UE}$} & [DL] {CFI } & {S-P-B-T} & {Robust beamforming with interference approximation} & {Sum rate, average interference} & {[S] Sim} \\ \hline

\cite{Chen2026RISCoChannelITSN } & NGSO$\leftrightarrow$TN & [DL] CFI & {C-P-N-T} & Joint BS beamforming, RIS phase shifts, and satellite PC & BS/satellite power, user SINR & [S] Sim \\
\hline

{\cite{Zheng2025MultiSatelliteRIS}} & {NGSO$_{\rm SAT}\rightarrow$GSO$_{\rm ES}$} & [DL] {CFI } & {S-P-N-T} & {Multi-LEO/multi-RIS beamforming with statistical CSI} & {LEO-user SINR, GSO INR} & {[Ku] Ana+Sim} \\ \hline

\cite{ChenLuo2026DistributedCooperativeBF} & NGSO$_{\rm SAT}\rightarrow$GSO$_{\rm ES}$ & [DL] CFI & C-P-N-T & Distributed beamforming with per-satellite GSO protection & LEO sum rate, interference at GSO users & [S] Sim$^{\dagger}$ \\ \hline

\cite{tt_jee2025isaccoex} & NGSO$\leftrightarrow$TN & [DL] CFI & C-P-N-T & Power + weighted-MMSE co-design with terrestrial ISAC & Sum rate, sensing quality & [Ku] Sim \\ \hline

{\cite{jalali2024downlink}} & {NGSO$_{\rm SAT}\rightarrow$GSO$_{\rm ES}$} & [DL] {CFI } & {C-P-N-T} & {Aggregate-interference-constrained satellites beamforming} & {Tx power per satellite, INR compliance} & {[Ka] Sim} \\ \hline

\multicolumn{7}{|l|}{\lightBG \textit{Interference-Aware Satellite Diversity}} \\
\hline

\cite{kim2023feasibility} & NGSO$_{\rm SAT}\rightarrow$NGSO$_{\rm UT}$ & [DL] CFI  & S-P-N-T & Interference-aware secondary satellite selection & SE,  INR, SINR &  [Ka]  Sim$^{\dagger}$ \\
\hline

\cite{min2026coexistence} & NGSO$_{\rm SAT}\rightarrow$NGSO$_{\rm UT}$ & [DL] CFI & S-P-N-T & Secondary satellite-to-cluster selection at handover &  Throughput, primary SINR, compliance & [Ka]  Sim$^{\dagger}$ \\ \hline

\cite{liu2023downlink } & NGSO$\rightarrow$GSO & [DL/UL] CFI & S-P-N-T & Downlink-uplink decoupled access with exclusion angles & Transmission rate  & [Ka] Ana+Sim \\ \hline

\cite{lin2026limiting} & NGSO$_{\rm SAT}\rightarrow$NGSO$_{\rm UT}$ & [DL] CFI & C-P-N-T & Probabilistic look-aside & Rate degradation vs.\ 3\% criterion & [Ku] Sim$^{\dagger}$\\ \hline

\cite{jalali2026direct} & NGSO$_{\rm SAT}\rightarrow$GSO$_{\rm ES}$ & [DL] CFI & S-P-N-T & User-satellite association + handover minimization & SE, EPFD, handover rate & [Ku]  Ana+Sim \\ 
\hline

\end{tabular}
\end{adjustbox}
\end{table*}

\subsubsection{Proactive Transmit Beamforming and Precoding} \label{sec:avoid_beam_precod}

Transmit beamforming whose interference constraints are set from geometry or statistical CSI rather than from measurements is avoidance by rule \textbf{R1}. A generic interference-constrained precoder maximizes the weighted sum rate of the served users subject to per-feed (or per-antenna) power limits and to an upper bound on the expected interference power at each protected receiver (an ES, a satellite, or a terrestrial user of another system). Intra-system precoding omits the interference constraint, whereas underlay inter-system designs include it; since the channel to the protected receiver is rarely known instantaneously, it is usually inferred from the geometry, the channel statistics, or a database.

At the BS, Sharma et al.~\cite{Sharma2013CROWNCOM} exploited the fact that GSO ESs always point toward the GSO arc, and therefore the interference from a terrestrial BS reaches them within a known angular sector. Based on this characteristic, linearly constrained minimum variance (LCMV) beamformers were designed to maximize the SINR of the terrestrial UE while limiting the radiation toward that sector, without knowledge of the exact number and positions of the satellite terminals. Kang et al.~\cite{Kang2024ICC} applied a similar principle to LEO uplinks, where each BS places spatial nulls toward the LoS directions of the visible satellites, computed from ephemeris, which kept the INR below $-6$~dB and the terrestrial SNR loss below 0.1~dB for 90\% of the time, whereas about 40\% of the transmissions exceeded an INR of $-6$~dB without nulling. In addition, nulling only the LoS paths performed almost as well as nulling the full multipath channel. At the satellite side, Cao et al.~\cite{cao2025interference} protected terrestrial UEs from a LEO downlink without CSI exchange, using an interference model built from the BS positions and the user distribution as a constraint in a closed-form minimum mean-square error (MMSE)-type beamformer with reduced complexity. The beamformer satisfied a {$-150$} dBW interference threshold with a sum rate close to that of the unconstrained MMSE beamformer. With a reconfigurable intelligent surface (RIS), Chen et al.~\cite{Chen2026RISCoChannelITSN} jointly optimized the BS beamforming, the RIS phases, and the LEO transmit power from statistical CSI under per-user SINR constraints; compared with a non-RIS architecture, the BS and satellite powers fell by 14--16 and 8.68~dB, and compared with weighted MMSE, the interference fell by 4--6~dB at the terrestrial users and by 15--20~dB at the satellite user. { Zheng et al.~\cite{Zheng2025MultiSatelliteRIS} jointly optimized the transmission of several LEO satellites and the phases of several RISs from statistical CSI, so that LEO downlinks serve their users while the interference at GSO ESs stays below an ITU-based threshold.}

Chen and Luo~\cite{ChenLuo2026DistributedCooperativeBF} distributed the LEO beamforming of a GSO--LEO system over the satellites with the alternating direction method of multipliers (ADMM), each satellite meeting its own share of the limit on interference at the GSO users; this design lost 8.58\% of the LEO sum rate relative to a centralized design with a system-level constraint. Between satellite and terrestrial networks, Jee and Andrews~\cite{tt_jee2025isaccoex} pre-optimized the satellite powers from the predictable satellite channels and then refined them jointly with the beamforming of a Ku-band TN that performs multistatic integrated sensing and communication (ISAC); with five spot beams, the sum rate stayed above 90\% of the interference-free value. 

Jalali et al. proposed aggregate interference-constrained beamforming that minimizes the transmit power of several LEO satellites under per-user SINR and per-station INR constraints at GSO ESs whose locations are taken from a database~\cite{jalali2024downlink}; it met the $-12.2$~dB limit in all cases with instantaneous CSI and 95.07\% of the time with average CSI, with substantially less power than zero-forcing (ZF). This shows a trade-off between the degree of protection on the one hand and the transmit power, computational complexity, and CSI knowledge and ES locations required on the other hand.

\subsubsection{Interference-Aware Satellite Diversity} 
\label{sec_avoid_diversity} 
Here, we address diversity (e.g., handover/switching and routing) decided in advance from ephemeris or predicted geometry. Kim et al.~\cite{kim2023feasibility} examined in-band sharing between the deployed Starlink and a then-unlaunched Kuiper constellation; they introduced an interference-aware selection of the secondary satellite that protects Starlink users with high probability at a cost of at most 2~dB average SINR (4~dB worst case) even with limited knowledge of Starlink's serving satellites, while Min et al.~\cite{min2026coexistence} replaced INR thresholds with the FCC's inter-round criteria themselves (0.4\% unavailability increase, 3\% throughput degradation) and chose the secondary satellite-to-cluster associations at every 15-s handover from predicted trajectories, which met both criteria and delivered up to 31\% more secondary throughput than INR-constrained selection tuned to the same limits.

Liu et al.~\cite{liu2023downlink} decoupled downlink and uplink access so that a terminal inside a GSO avoidance area uplinks through a different satellite, which raised the uplink rate by 20\% and the sum rate by about 17\%. Lin et al.~\cite{lin2026limiting} replaced deterministic look-aside against the mutual downlink interference at the UTs of two NGSO constellations by a probabilistic rule computed from ephemeris only and evaluated it with Starlink and OneWeb orbital parameters against the FCC 3\% criterion; the median cost of look-aside stays below 1\% for the large constellation and about 3.5\% for the small one, and the probabilistic rule outperforms no action, permanent look-aside, and band splitting. Jalali et al.~\cite{jalali2026direct} associated users with satellites around interference-prone in-line areas, without knowledge of GSO ES positions, while consistently meeting the minimum spectral efficiency (SE) requirement and cutting the handover rate by 91.1\% against a sum-rate-maximizing baseline and the high-interference probability by 61.5--83.3\%.

\section{Interference Detection Techniques} 
\label{Sec_detection}

Detection identifies the \emph{presence} of interference in the received signal; in W$^{3}$H terms, it is \textit{When}=Reactive and typically \textit{Who}=Victim. Here, we group methods by what the received signal is compared against: a threshold, a noise floor, or a known signal structure (statistical tests), or a model of the interference-free link. Detection performance is usually measured by the probability of detection (PoD), i.e., the proportion of actual interference instances that are correctly identified, also known as recall, whereas the probability of false alarm (PoFA) is the fraction of interference-free observations declared interfered. The area under the ROC curve (AUC) summarizes the PoD--PoFA trade-off over all thresholds.

\subsection{Statistical Tests on the Received Signal}
\label{Sec_detection_A}

Detection can be defined as a binary hypothesis test between $\mathcal{H}_0$ (no interference) and $\mathcal{H}_1$ (interference present). The simplest energy detector (ED) compares the average power of the received samples in \eqref{eq:rx} with a threshold set for a target PoFA~\cite{kay1998}. The ED requires no prior knowledge of the interfering waveform, but in SatCom the desired carrier is always present, so the ED measures signal plus interference, and its threshold becomes sensitive to noise power and desired-signal uncertainty~\cite{Makarfi13}. To address this, Politis et al.~\cite{Politis16} proposed a two-step algorithm for on-board interference detection that first removes the known pilot signal from the total received signal, then applies an ED to the remainder. Its real-time implementation on a Universal Software Radio Peripheral (USRP) with a channel emulator reached PoD close to 1 at low INR of about $-8$~dB, where the conventional ED achieved 0.27, i.e., an 8--10~dB gain~\cite{8340048}; then, they derived an interference-to-signal-plus-noise ratio (ISNR) threshold at which uplink interference becomes harmful for a Ka-band broadcasting feeder link under clear-sky and rain conditions~\cite{politis2016harmful}, and extended cancellation from pilots to decoded data to detect weak uplink interference, at the price of a false-alarm rate that depends on decoding errors~\cite{politis2017weak}.

Frequency-domain detectors of the consecutive mean excision (CME) family estimate the threshold from the data itself, iteratively separating noise bins from interference bins, which also localizes the RFI. Cui et al.~\cite{cui2025efficient} aimed to make the forward CME (FCME) variant cheap enough for resource-constrained payloads by iterating over non-uniformly sized segments instead of individual bins; they achieved a PoD comparable to FCME while running about 2--7 times faster (depending on the interference type), and still detected partial-band interference with 80\% relative bandwidth, where CME and FCME nearly fail. Robustness to a non-flat noise floor is the practical property energy detection lacks in transponder monitoring. Vemuri Sai et al.~\cite{vemurisai2025automated} applied multi-scale wavelet edge detection with median-absolute-deviation (MAD) thresholds to segment the carriers of frequency-division multiple access (FDMA) GSO transponders, after which abrupt carrier-power changes, noise-floor elevation, and carriers absent from the frequency plan are flagged. On recorded transponder spectra with injected interference, noise-floor rises above 2~dB were detected with probability above 95\%. 

Where something is known about the interferer, exploiting it beats measuring energy. Matched filtering can maximize the deflection; the difficulty in interference monitoring is that the interferer rarely cooperates. Cyclostationary detection uses the periodic second-order statistics that modulated signals exhibit and noise does not, and shaped-feature detectors match an expected spectral profile~\cite{Dimc15}  (Section~\ref{Sec_avoidance_B}). For D2D links, Liu et al.~\cite{Liu2025D2DDetection} exploited the satellite's idle slots at a four-element handset array; a cumulative-sum (CUSUM) test detects terrestrial interference from a known direction within 3 samples on average at INR~1~dB and a fixed false-alarm rate, and a generalized likelihood-ratio (GLR) test with a root-MUSIC (multiple signal classification) direction estimate needs about 6 samples when the direction is unknown.

\subsection{Comparison with a Model of the Interference-Free Link}  

Detection can also be framed as an anomaly detection task, where a model of what the link looks like when nothing is wrong is estimated or learned offline, and received data that deviate from it are flagged. He et al.~\cite{he2025analysis} estimated the center of interference-free SCMs and declared interference when the information-geometric distance to it is large; beyond about 50 samples, they detected the downlink CFI that Starlink satellites cause at a OneWeb ES more reliably than an ED, which is better below about 18 samples.

\begin{figure}[!t]
    \centering
    \includegraphics[width=3.0in]{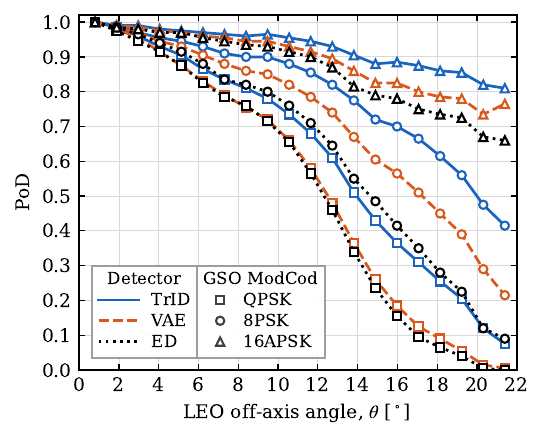}
    \caption{PoD versus LEO off-axis angle $\theta$ (as seen from the GSO ES) for the TrID, VAE, and ED detectors under different GSO ModCods~\cite{Saifaldawla2024GenAI}.}
    \label{fig_DetectionOffaxis}
\end{figure}

Saifaldawla et al.~\cite{Saifaldawla2024convolutional} trained convolutional AEs (CAEs) on interference-free GSO downlinks, tested them under Starlink interference, and showed that one model per GSO modulation and coding (ModCod) outperforms a single model for all ModCods, reaching a PoD of 89.94\% against 78.93\% for the ED. In~\cite{Saifaldawla2024GenAI}, the same group introduced a Transformer-based interference detector (TrID) and a VAE, compared time-domain and PSD inputs across ModCods, NGSO off-axis angles (Fig.~\ref{fig_DetectionOffaxis}), bandwidth overlaps, and INRs, and publicly released the underlying dataset; they concluded that time-domain inputs carry better features, and TrID consistently outperformed the other detectors. This dataset has since been reused by later learned detectors. On it, Yang et al.~\cite{yang2025dualattwavenet} added bidirectional time--frequency attention and a wavelet loss, improving the AUC of TrID (0.83) by 12\% with 50\% shorter inference. Li et al.~\cite{Li2026SatEAE} decomposed the signal received at a GSO terminal under NGSO downlink interference by empirical mode decomposition (EMD) and fed two intrinsic mode functions to a dual-stream AE whose exponentially weighted moving-average threshold adapts online; they reported the highest AUC among the compared detectors (0.944), over 96\% accuracy across bandwidth-overlap ratios, a PoD at an INR of $-4$~dB raised from 27\% to 74.4\%, and about 4.2~ms per sample. 
 
The alternative to setting a threshold well is not needing a single one. The semi-supervised Agon framework~\cite{Yang2026Agon} pre-trains a dual-attention Transformer with masked autoencoding on unlabeled data and fine-tunes it as a threshold-free classifier on few labels (802 samples, 6.5\% of the data); it reached an AUC of 0.9327 on the public dataset and an AUC of 0.9085 on a denser TLE-driven set of downlink interference from visible Starlink or OneWeb satellites at an NGSO ES, where TrID falls to 0.7253, and its waveforms were also emitted by an indoor RF testbed. For intentional interference, Pellaco et al.~\cite{pellaco2019spectrum} predicted the next spectrum frame of a ground-station monitor with an LSTM and flagged the residual, using real spectra with artificially injected interference and under 1~ms per prediction. Wigchert et al.~\cite{wigchert2025detection} detected drone-borne spoofing of Iridium signals with a one-class sparse AE trained only on legitimate traffic, validated in a real measurement campaign with an SDR spoofer at different altitudes. Transmitter fingerprints serve the same purpose; SatIQ~\cite{Smailes2023SatIQ} learned the hardware fingerprints of Iridium satellites from over 1.7~million messages recorded from operational satellites and detected messages that did not match the claimed transmitter, raising the cost of spoofing and replay. 

\begin{table*}
\caption{Comparison of interference detection techniques.}
\label{tab:detection_summary}
\begin{adjustbox}{width=2\columnwidth}
\centering
\scriptsize
\renewcommand{\arraystretch}{1.15}
\begin{tabular}{|c|>{\arraybackslash}p{2.6cm}|l|c|>{\arraybackslash}p{5.8cm}|>{\arraybackslash}p{4.2cm}|l|}
\hline
\textbf{Ref.} &
\textbf{Scenario(s)} &
\textbf{RFI type} &
\textbf{W$^{3}$H} &
\textbf{Proposed Method(s)} &
\textbf{KPI(s)} &
\textbf{Eval.} \\
\hline

\multicolumn{7}{|l|}{\lightBG \textit{Statistical Tests on the Received Signal}} \\
\hline

\cite{8340048} & Any$_{\rm ES}\rightarrow$GSO$_{\rm SAT}$ & [UL] Any RFI & V-R-B-T & Pilot-aided cancellation + ED on practical threshold & PoD, PoFA vs. INR & [--] Testbed \\
\hline

\cite{politis2016harmful} & Any$_{\rm ES}\rightarrow$GSO$_{\rm SAT}$ & [UL] Any RFI & V-R-B-T & Harmful-ISNR threshold + ED analysis & ISNR threshold, PoD, PoFA & [Ka] Ana+Sim \\ \hline

\cite{politis2017weak} & Any$_{\rm ES}\rightarrow$GSO$_{\rm SAT}$ & [UL] Weak RFI & V-R-B-T & Decode-and-cancel + ED (data domain) & PoFA, PoD & [--] Ana+Sim \\ \hline

\cite{cui2025efficient} & Any$\rightarrow$NTN$_{\rm SAT}$ & [UL] NBI, WBI & V-R-B-T & Segment-based FCME with adaptive segmentation & PoD, PoFA, Detection runtime &  [--] Sim \\ \hline

\cite{vemurisai2025automated} & Any$\rightarrow$GSO$_{\rm SAT}$ & [UL] CFI, ACI & V-R-G-T & Multi-scale wavelet carrier segmentation, MAD thresholds & PoD, PoFA, Detection latency &   [--] Real+Sim \\ \hline

\cite{Liu2025D2DDetection} & TN$\rightarrow$NTN$_{\rm UE}$ & [DL] CFI & V-R-U-T & CUSUM or GLR with root-MUSIC direction estimate & PoFA, Detection latency & [L] Sim \\ \hline

\multicolumn{7}{|l|}{\lightBG \textit{Comparison with a Model of the Interference-Free Link}} \\
\hline

\cite{he2025analysis } & NGSO$_{\rm SAT}\rightarrow$NGSO$_{\rm ES}$ & [DL] CFI & V-R-G-T & Information-geometry distance-to-center & PoD vs.\ sampling points & [Ku]  Sim$^{\dagger}$ \\ \hline

\cite{Saifaldawla2024convolutional} & NGSO$_{\rm SAT}\rightarrow$GSO$_{\rm ES}$ & [DL] CFI & V-R-U-AI & CAE AI-based anomaly detectors & PoD, AUC & [Ku] Sim$^{\dagger}$ \\
\hline

\cite{Saifaldawla2024GenAI} & NGSO$_{\rm SAT}\rightarrow$GSO$_{\rm ES}$ & [DL] CFI, ACI & V-R-U-AI & VAE and TrID AI-based anomaly detectors  & PoD vs. off-axis angle, INR and ModCod & [Ku] Sim$^{\dagger}$ \\
\hline

\cite{yang2025dualattwavenet} & NGSO$_{\rm SAT}\rightarrow$GSO$_{\rm ES}$ & [DL] CFI & V-R-U-AI & Bidirectional time-frequency attention + wavelet loss & AUC, F1, inference time &  [Ku] Sim$^{\dagger}$  \\ \hline

\cite{Li2026SatEAE} & NGSO$_{\rm SAT}\rightarrow$GSO$_{\rm ES}$ & [DL] CFI  & V-R-U-TAI & EMD + dual-stream AE + adaptive threshold & AUC, PoD vs. off-axis angle and INR &  [Ku] Sim$^{\dagger}$ \\ \hline

\cite{Yang2026Agon} & NGSO$_{\rm SAT}\rightarrow$NGSO$_{\rm ES}$ & [DL] CFI & V-R-U-AI & SSL-based masked-AE + multi-task fine-tuning & AUC, modulation-classification accuracy &  [Ku] Sim$^{\dagger}$+Testbed \\ \hline

\cite{pellaco2019spectrum} & Jammer$\rightarrow$SatCom$_{\rm ES}$ & [DL] Jamming & V-R-G-AI & LSTM-based spectrum prediction + residual detection & Detection reliability, latency & [--] Real+Sim \\ \hline

\cite{wigchert2025detection} & Spoofer$_{\rm UAV}\rightarrow$NGSO$_{\rm UT}$ & [DL] Spoofing & V-R-U-AI & One-class sparse AE on IQ histograms & AUC per scenario and samples per image &  [L] Real \\ \hline

\cite{Smailes2023SatIQ} & Spoofer$\rightarrow$NGSO$_{\rm UT}$ & [DL] Spoofing & V-R-G-AI & Transmitter-fingerprint authentication (Siamese NN + AE) & Equal error rate, AUC & [L] Real \\ \hline

\end{tabular}
\end{adjustbox}
\end{table*}

\section{Interference Analysis Techniques} 
\label{Sec_analysis}

Once interference has been detected, analysis determines what it is, how strong it is, and where it comes from. It estimates the quantities that mitigation and enforcement need. Analysis is therefore reactive (\textit{When}=R), and we group it into characterization and classification, and localization.

\subsection{Interference Characterization and Classification}
\label{subsec_classification}

Characterization estimates the spectral, temporal, and statistical parameters of an interferer, classification assigns it to a type, and identification attributes it to a source. We organize the works by the question they answer: where and when the interference occupies the spectrum, what kind of signal it is, and who transmits it.

\subsubsection{Spectral and Temporal Occupancy}

Spectral characterization relies on PSD estimation. Frequency-domain detectors such as  CME~\cite{cui2025efficient} and wavelet-based carrier segmentation~\cite{vemurisai2025automated} already return this information, since they label each frequency bin or carrier as noise or interference (Section~\ref{Sec_detection_A}). A learned classifier maps features extracted from the observation to the most probable class; the class set typically includes an interference-free class, so that detection and classification are solved at once; when the remaining classes are sub-bands or time--frequency regions rather than interference types, the output is an occupancy map. Daoud et al.~\cite{daoud2023based} showed that a CNN fed with the magnitude of a reduced-dimension fast Fourier transform (FFT) gave the best accuracy in detecting NGSO uplink interference into a Ka-band GSO satellite and locating it in the spectrum. Eappen et al.~\cite{Eappen2025NeuromorphicInterference} ran the same task, classifying NGSO uplink interference at a GSO satellite, with SNNs on a Loihi~2 neuromorphic chip against a CNN on a Xilinx Versal AI accelerator, reporting up to about two orders of magnitude lower energy per inference for the SNNs at comparable accuracy. Diaz-Alvarez et al.~\cite{DiazAlvarez2025} trained a CNN to detect NGSO interference in a Ka-band GSO link and to locate it in one of five sub-bands; accuracy reached 96\% (frequency-domain input) and 100\% (time-domain input) under the training conditions, but fell below 80\% when the SNR shifted, and below 20\% in the time domain when the modulation changed, whereas changing the carrier frequency from C to Ka band did not degrade it, which is the clearest quantification so far of the generalization problem of learned SatCom classifiers. Finer outputs are possible. Qin et al.~\cite{Qin2022InterferencePatterns} treated short-time Fourier transform (STFT) images of LEO satellite--ground links as an object-detection problem, so that each detected box gives the jamming type (e.g., tone, hopping, or sweep) together with its start and stop times and frequency range; the timing and frequency errors stayed below 4~ms and 6~kHz in a 2~MHz monitoring band. Pavitpok et al.~\cite{Pavitpok2026RFISegmentation} segmented interference pixel by pixel in Ku-band spectrograms from a 12-m ground station; synthetic narrowband, broadband, impulsive, and frequency-varying interference superimposed on real backgrounds was refined by a conditional generative adversarial network (cGAN) and used to train a U-Net, reaching an intersection-over-union (IoU) of 0.849 and an F1-score of 0.918 on real backgrounds with injected synthetic interference and outperforming threshold-based segmentation.

\subsubsection{Waveform and Interference-type Classification}

Model-based classifiers exploit the structure of digital modulations. For cognitive satellite links with strong CFI, Gouldieff et al.~\cite{gouldieff2017blind} analyzed the $M$th-power transformation of the co-channel mixture of a primary and a secondary satellite signal received by a single-antenna UT; its spectral lines reveal how many signals overlap and their residual carrier-frequency offsets (CFOs), after which the ModCod of each signal is classified from the same transformation, blindly, at signal-to-interference ratios down to 0~dB, and at low complexity; quadrature phase-shift keying (QPSK) and 16-ary quadrature amplitude modulation (16QAM) remained the hardest pair to separate. Ujan et al.~\cite{Ujan2020HierarchicalRFI} combined hand-crafted features with learning on an emulated link of the Digital Video Broadcasting--Satellite second-Generation (DVB-S2) standard; statistical and wavelet features with a multilayer perceptron (MLP) first recognized continuous-wave, multi-tone, and chirp jamming with up to 99.81\% accuracy, and higher-order cumulants (HOC) then classified the modulation of the desired signal with about 81--91\% accuracy; accuracy fell to 55--67\% at noise levels not seen in training. Henarejos et al.~\cite{Henarejos2019dl} classified the interfering technology itself; they mixed real captured DVB-S2 Ku-band signals with real Long Term Evolution (LTE), Universal Mobile Telecommunications System (UMTS), and Global System for Mobile
Communications (GSM) signals at controlled SIR, detected the interference from AE reconstruction-error statistics, and identified the technology with an LSTM network, with the highest accuracy at low SIR.

For jamming of SatCom UTs in the downlink, Liu et al.~\cite{Liu2026SatelliteInterferenceRecognition} addressed the shift caused by different orbits and propagation environments with a domain-adversarial disentanglement network; separate streams extract interference and channel features, a gradient-reversal layer (GRL) removes channel information from the interference features, and a Kullback--Leibler (KL) penalty keeps interference information out of the channel features. Trained on simulated GSO-rain and MEO-suburban links and tested on LEO-open and LEO-urban links over 15 jamming types, it reached 98.49\% average accuracy, losing 2.19\% from source to target domains against 5.62\% for a CNN, and kept over 97\% accuracy with only 5\% labeled target data.

\begin{table*}
\caption{Comparison of interference analysis techniques (Interference Characterization and Classification).}
\label{tab:analysis_Identification_summary}
\begin{adjustbox}{width=2\columnwidth}
\centering
\scriptsize
\renewcommand{\arraystretch}{1.15}
\begin{tabular}{|c|>{\arraybackslash}p{2.3cm}|l|c|>{\arraybackslash}p{6.28cm}|>{\arraybackslash}p{4.4cm}|l|}
\hline
\textbf{Ref.} &
\textbf{Scenario(s)} &
\textbf{RFI type} &
\textbf{W$^{3}$H} &
\textbf{Proposed Method(s)} &
\textbf{KPI(s)} &
\textbf{Eval.} \\
\hline
\multicolumn{7}{|l|}{\lightBG \textit{Spectral and Temporal Occupancy}} \\
\hline

\cite{daoud2023based} & NGSO$_{\rm UT}\rightarrow$GSO$_{\rm SAT}$ & [UL] CFI  & V-R-B-AI & On-board CNN detector/sub-band classifier with FFT inputs & Detection/classification accuracy & [Ka] Sim \\ \hline

\cite{Eappen2025NeuromorphicInterference} & NGSO$_{\rm UT}\rightarrow$GSO$_{\rm SAT}$ & [UL] CFI  & V-R-B-AI & SNN on Loihi 2 vs.\ CNN on Xilinx VCK5000 & Accuracy, energy and latency per inference & [Ka] Sim \\ \hline

\cite{DiazAlvarez2025} & NGSO$_{\rm SAT}\rightarrow$GSO$_{\rm ES}$ & [--] CFI & V-R-G-AI & CNN detector/sub-band classifier, time vs.\ frequency inputs & Accuracy vs.\ frequency/SNR/modulation & [Ka] Sim \\ \hline

\cite{Qin2022InterferencePatterns} & Jammer$\rightarrow$NGSO & [DL/UL] Jamming & V-R-N-AI &  Object detection on STFT images & Precision/recall, time and frequency RMSE & [--] Sim \\ \hline

\cite{Pavitpok2026RFISegmentation} & Any$\rightarrow$SatCom$_{\rm ES}$ & [DL] NBI, WBI & V-R-G-AI & cGAN-refined spectrograms + U-Net pixel-level segmentation & IoU, F1-score & [Ku] Real+Sim \\ \hline

\multicolumn{7}{|l|}{\lightBG \textit{Waveform and Interference-type Classification}} \\
\hline

\cite{gouldieff2017blind} & SatCom$\rightarrow$SatCom$_{\rm UT}$  & [DL] CFI & V-R-U-T & $M$th-power transformation: CFOs and modulation recognition & Detection rate, correct classification rate & [--] Sim \\ \hline

\cite{Ujan2020HierarchicalRFI} & Jammer$\rightarrow$SatCom$_{\rm UT}$ & [DL] Jamming & V-R-U-TAI &  Wavelet features + MLP (waveforms), HOC + MLP (ModCods)  & Classification accuracy & [--] Testbed \\ \hline

\cite{Henarejos2019dl} & TN$_{\rm BS}\rightarrow$SatCom$_{\rm UT}$ & [DL] CFI & V-R-U-AI & AE error-statistics detection + LSTM classifier & Classification accuracy vs.\ SIR & [Ku] Real \\ \hline

\cite{Liu2026SatelliteInterferenceRecognition} & Jammer$\rightarrow$SatCom$_{\rm UT}$ & [DL] Jamming & V-R-U-AI & Dual-stream domain-adversarial disentanglement (GRL + KL) & Accuracy across orbit/channel domains & [--] Sim \\ \hline

\multicolumn{7}{|l|}{\lightBG \textit{Source Identification and Impact Assessment}} \\
\hline

\cite{nguyen2026modulation} & NGSO$_{\rm SAT}\rightarrow$RAS & [DL] CFI & V-R-G-T & $N$th-power CFO estimation + Gaussian likelihood classifier & Accuracy vs.\ SNR and observation time & [L] Sim+Real \\ \hline

\cite{Wu2019SEI} & Any$_{\rm UT}\rightarrow$SatCom$_{\rm SAT}$ & [UL] Any RFI & V-R-G-AI & Specific emitter identification with probabilistic NNs & Identification accuracy, AUC & [L] Real \\ \hline

\cite{cakaj2010uplink } & Any$\rightarrow$NGSO$_{\rm SAT}$ & [UL] CFI, IM & V-R-G-T & FFT spectrum/spectrogram + Doppler curve  monitoring& Beacon characteristics, masked bursts & [UHF] Real \\ \hline

\cite{AlJumaily2022} & TN$_{\rm BS}\rightarrow$GSO$_{\rm ES}$ & [DL] OOB & V-R-G-T & Spectral comparison at LNB output with on/off test & SNR, received 5G power & [C] Real \\ \hline

\cite{Celidonio2026} & NTN$_{\rm SAT}\rightarrow$TN$_{\rm UE}$ & [DL] CFI & V-R-U-T & Emulation of 5G-NR LEO downlink into 5G-NR receivers & Receiver desensitization, INR & [UHF/L/S] Testbed \\ \hline

\cite{divruno2023unintended} & NGSO$_{\rm SAT}\rightarrow$RAS  & [DL] NBI, WBI & V-R-G-T & LOFAR observation + constellation simulation & Flux density, data loss & [VHF] Real \\ \hline

\cite{grigg2025growing} & NGSO$_{\rm SAT}\rightarrow$RAS & [DL] NBI, WBI & V-R-G-T & SKA-Low prototype imaging with satellite identification & Detections, affected-image fraction & [VHF] Real \\ \hline

\end{tabular}
\end{adjustbox}
\end{table*}

\subsubsection{Source Identification and Impact assessment}

Enforcement and coordination require knowing who transmits the interference. Cooperative identification removes the inference step altogether. Carrier ID (CID), standardized in ETSI TS~103~129~\cite{etsi_cid} and recommended for occasional-use FSS earth stations by ITU-R S.2062~\cite{itu_s2062}, embeds a low-rate spread-spectrum identifier under each uplink carrier, 17.5--27.5~dB below the carrier's center PSD, that carries a globally unique modulator identifier and, optionally, the geolocation and contact details of the source operator. An operator who observes an interfering carrier can then decode who transmits it. By construction, CID resolves accidental and unintentional interference from compliant systems, but not interference from non-cooperative operators, jammers, or legacy equipment. To let a radio telescope trigger reactive control of a cooperating LEO constellation, Nguyen and Watson~\cite{nguyen2026modulation} estimated the carrier offset and symbol rate of a received downlink from the spectral peaks of its $N$th-power spectrum, recognized its modulation from twelve statistical features (e.g., variances, kurtosis, and cumulants) with a Gaussian likelihood classifier, and attributed the signal to the cooperating satellite when modulation, symbol rate, and center frequency matched its known transmission parameters; in an over-the-air test with a LEO small satellite, the downlink was recognized with over 99\% accuracy at about 4~dB SNR from 12~ms of samples.

Without cooperation, identification combines measurements with knowledge of the system. Learned emitter identification separates known transmitters by their hardware impairments: Wu et al.~\cite{Wu2019SEI} identified which of several uplink terminals sharing a transponder had transmitted, using probabilistic neural networks. Like CID, it recognizes only transmitters it was trained on and assigns an unknown emitter to the closest known one. In the 406.0--406.1~MHz Cospas-Sarsat distress-beacon band, which is protected under the RR~\cite{ITU_RR_2024}, Cakaj et al.~\cite{cakaj2010uplink} measured the time, frequency, and power of interference from spectra of the band repeated by the satellites; a Doppler curve without a valid beacon identification code marks an interferer and also serves to locate it (Section~\ref{subsec_localization}). Field identification can also exploit control of the suspected source; Al-Jumaily et al.~\cite{AlJumaily2022} traced degraded reception at a C-band ES to a nearby 5G BS operating at 3.4--3.6~GHz by comparing the spectra at the LNB output with the BS switched on and off. Although outside the satellite band, the 5G signal entered through the dish sidelobes and saturated the LNB, reducing the SNR from 9.7 to 7.9~dB; a narrowband LNB with a band-pass filter restored it to 9.5~dB.

Impact assessment quantifies what measured interference does to the victim, which is the evidence regulators and operators act upon. For D2D, Celidonio and Consalvi~\cite{Celidonio2026} injected a 5G-NR-like signal representing a LEO downlink into a noise-like 5G-NR victim signal in a conducted laboratory setup, at 763, 1482, 2150, and 2635~MHz and found a 1~dB desensitization when the interferer is 5--6~dB below the receiver noise floor, i.e., at INR $\approx-6$~dB, which supports the protection criterion used in D2D coexistence studies~\cite{pastukh2026direct}. Unintended electromagnetic radiation from NGSO satellites is an emerging source of interference to other services; LOw-Frequency ARray (LOFAR) observations detected broadband and narrowband radiation between 110 and 188~MHz from 47 of 68 Starlink satellites~\cite{divruno2023unintended}, and a survey with a prototype station of the low-frequency Square Kilometre Array (SKA-Low)  recorded 112,534 detections of 1,806 Starlink satellites between 73 and 235~MHz, with up to about 30\% of images affected at the worst frequencies and most detections from second-generation satellites, including D2D ones~\cite{grigg2025growing}. Because this radiation is produced by on-board electronics rather than by the transmitters that the RR regulate, no ITU limit currently covers it (Section~\ref{Sec_regulation}). When monitoring identifies harmful interference from another administration's station, the formal route is the ITU procedure of RR Article~15, under which administrations exchange the technical details of the event, including the estimated source location~\cite{ITU_RR_2024}.

\subsection{Interference Localization and Geolocation Methods}
\label{subsec_localization}

We group the methods by the measurement that constrains the emitter position: differences between two or more simultaneous satellite paths, the direction of arrival at an antenna, or the evolution of the received signal as a satellite moves. 

\subsubsection{Multi-satellite-based Geolocation}
Uplink interference into a transparent GSO satellite is geolocated by correlating the interfering signal received through the victim satellite and through an adjacent satellite; the time difference of arrival (TDOA) and frequency difference of arrival (FDOA) between the two paths constrain the emitter position, given the positions and velocities of both satellites; the known downlink delays and transponder frequency translations are removed beforehand, typically by calibration with a reference emitter at a known location. In practice, both are extracted from the peak of the cross-ambiguity function (CAF) of the two captures, and the position is found by numerical or search-based solvers. Hao et al.~\cite{Hao2021SatelliteGeolocationOverview} reviewed this practice and identified the ephemeris velocity error as the dominant FDOA error source, the absence of delay information for continuous-wave interferers, and the challenges posed by high-frequency bands, spot beams, NGSO satellites, and on-board processing.

The interferer is usually weak in the adjacent satellite's sidelobe, so integration time is the first lever. Wu et al.~\cite{Wu2018TDOAFDOALTA} segmented long captures and compensated the Doppler drift between segments before accumulating them, improving TDOA/FDOA estimation for weak ground uplink interference and validating the approach on real satellite measurements, and Hao et al.~\cite{hao2019satellite} geolocated ground interferers received about 30~dB below the noise on the adjacent GSO satellite by long-time coherent integration with segment-wise delay--Doppler (DD) compensation, estimating the position directly instead of first estimating TDOA and FDOA. In a real experiment with Chinasat~6B as the GSO satellite under uplink interference and Asiasat~4 as adjacent satellite, Zhou et al.~\cite{zhou2017influence} showed that ultra-wideband sampling reduces the average geolocation error to 10--15.7~km from 23.4--43.9~km with narrowband sampling.  
The second lever is orbital knowledge. Amishima~\cite{Amishima2025GEOOrbitTDOA} quantified this dependence end to end; determining the two GSO orbits by TDOA from three known ground stations over 24~h gives about 0.4~km position and 0.03~m/s velocity error and an accuracy of about 8~km in geolocating terrestrial sources of uplink interference in favorable geometry, but a nearly collinear station layout degrades it to about 120~km, whereas adding stations beyond three improves it by at most about 17\%. For a ground emitter received by one LEO and one MEO satellite, Fan et al.~\cite{Fan2026EphemerisTDOAFDOA} fused multi-epoch TDOA/FDOA measurements with uncertainty-aware weighted least squares (WLS) to mitigate ephemeris errors, improving localization robustness and approaching the hybrid Cram\'er--Rao lower bound (CRLB). Elgamoudi et al.~\cite{Elgamoudi2021} analyzed geolocation measurements and tracking filters for RFI sources and found that no filter dominates; for moving emitters with unknown dynamics, the authors found their own Gauss--Hermite quadrature filter combined with $H_\infty$ filtering the most robust, which matters because a jammer has no obligation to follow any assumed motion model.

\subsubsection{Array-Based Direction Finding}
Array-based direction finding (DF) estimates the azimuth and elevation of interfering signals by exploiting spatial phase differences across antenna elements. High-resolution techniques, such as MUSIC, estimation of signal parameters via rotational invariance techniques (ESPRIT), and Capon beamforming, use spatial covariance information to distinguish incident signals (e.g., the SCM).  MUSIC scans a pseudo-spectrum built from the noise subspace of the SCM; however, its search cost and the need to know the number of sources are two practical obstacles for satellites. Arora et al.~\cite{Arora2018DriftVirtualArray} synthesized a virtual array from the station-keeping drift of a GSO satellite, built the covariance on board from a single segmented snapshot, and estimated the two-dimensional direction of ground interferers with MUSIC, whose search can run on the ground. At the satellite receiving array, Li et al.~\cite{Li2022RNEATMUSIC} reduced the workload of 2D-MUSIC by three-quarters by restricting its search to regions predicted by a neuro-evolution network, then handled coherent signals, such as multipath reflections, at low SNR by estimating the number of sources with a deep neural network (DNN) before root-weighted subspace fitting (root-WSF)~\cite{Li2022RobustSatDOA}.

Direction can also be estimated from the known patterns of existing communication beams. He et al.~\cite{He2018MultibeamLocalization} located GSO uplink interferers from the received-power differences across co-frequency beams, and Ma et al.~\cite{Ma2023SingleBeamDirectionFinding} located uplink jammers of a GSO satellite with a single existing beam, combining coarse cross scanning with iterative angular refinement, and validated the method in field experiments. Localization needs accurate angles but tolerates delay, whereas on-board nulling needs fast, approximate angles of several sources~\cite{Meral2026AdaptiveDOATracking,Zhang2026MultiSatelliteAntiJamming}; learning helps by narrowing the search or counting the sources.

\begin{table*}
\caption{Comparison of interference analysis techniques (Interference Localization and Geolocation Methods).} 
\label{tab:analysis_localization_summary}
\begin{adjustbox}{width=2\columnwidth}
\centering
\scriptsize
\renewcommand{\arraystretch}{1.15}
\begin{tabular}{|c|>{\arraybackslash}p{2.2cm}|l|c|>{\arraybackslash}p{6.2cm}|>{\arraybackslash}p{4.1cm}|l|}
\hline
\textbf{Ref.} &
\textbf{Scenario(s)} &
\textbf{RFI type} &
\textbf{W$^{3}$H} &
\textbf{Proposed Method(s)} &
\textbf{KPI(s)} &
\textbf{Eval.} \\
\hline
\multicolumn{7}{|l|}{\lightBG \textit{Multi-satellite-based Geolocation}} \\
\hline

\cite{Wu2018TDOAFDOALTA} & Any$_{\rm ES}\rightarrow$GSO$_{\rm SAT}$ & [UL] CFI & V-R-N-T & Segmented captures + FDOA-compensated accumulation & Accumulated SNR gain, FDOA accuracy & [--] Real \\ \hline

\cite{hao2019satellite} & Any$_{\rm ES}\rightarrow$GSO$_{\rm SAT}$ & [UL] CFI & V-R-N-T & Direct geolocation with long-time coherent integration & Localization accuracy vs.\ SNR & [--] Sim \\ \hline

\cite{zhou2017influence} & Any$_{\rm ES}\rightarrow$GSO$_{\rm SAT}$ & [UL] CFI & V-R-N-T & Ultra-wideband vs.\ narrowband sampling & Average geolocation error & [--] Real \\ \hline

\cite{Amishima2025GEOOrbitTDOA} & Any$_{\rm ES}\rightarrow$GSO$_{\rm SAT}$ & [UL] CFI & V-R-N-T & Multi-station TDOA orbit determination + geolocation & Orbit error, geolocation RMSE & [Ku] Ana+Sim  \\ \hline

\cite{Fan2026EphemerisTDOAFDOA} & Any$_{\rm ES}\rightarrow$NGSO$_{\rm SAT}$ & [UL] CFI & V-R-N-T & Multi-epoch TDOA/FDOA + uncertainty-aware WLS & Geolocation RMSE, hybrid CRLB & [L] Ana+Sim$^{\dagger}$ \\ \hline

\multicolumn{7}{|l|}{\lightBG \textit{Array-Based Direction Finding}} \\
\hline

\cite{Arora2018DriftVirtualArray} & Any$_{\rm ES}\rightarrow$GSO$_{\rm SAT}$ & [UL] CFI  & V-R-B-T & Satellite-drift virtual array + 2D MUSIC & DOA RMSE, complexity & [S] Sim \\ \hline

\cite{Li2022RNEATMUSIC} & Any$_{\rm ES}\rightarrow$NTN$_{\rm SAT}$ & [UL] CFI & V-R-B-TAI & Neuro-evolution-restricted 2D-MUSIC search & Resolution, workload & [--] Sim \\ \hline

\cite{Li2022RobustSatDOA} & Any$_{\rm ES}\rightarrow$NTN$_{\rm SAT}$ & [UL] CFI & V-R-B-TAI & DNN source counting + root-WSF DOA & Source-count accuracy, DOA error & [--] Sim \\ \hline

\cite{He2018MultibeamLocalization} & Any$_{\rm ES}\rightarrow$GSO$_{\rm SAT}$ & [UL] CFI & V-R-N-T & Signal-strength distribution across spot beams & Localization precision & [S] Ana+Sim \\ \hline

\cite{Ma2023SingleBeamDirectionFinding} & Jammer$\rightarrow$GSO$_{\rm SAT}$ & [UL] Jamming  & V-R-N-T & Single-beam cross scanning + equal-field refinement & Angular error & [X] Sim+Testbed \\ \hline

\multicolumn{7}{|l|}{\lightBG \textit{Satellite-Motion-Based Geolocation}} \\ \hline

\cite{Kalantari2016SingleSatelliteFoA} & Any$_{\rm ES}\rightarrow$NTN$_{\rm SAT}$ & [UL] NBI  & V-R-N-T & Single-satellite FOA + reference calibration & Geolocation RMSE & [Ka] Sim \\ \hline

\cite{Shen2023PassiveSingleSatelliteEMI } & Any$_{\rm ES}\rightarrow$NGSO$_{\rm SAT}$ & [UL] CFI & V-R-N-T & Blind cross-correlation Doppler estimation + constrained UKF & Geolocation error & [UHF/C/X/Ku] Sim$^{\dagger}$ \\ \hline

\cite{Ding2025DopplerAccelerationUKF} & Any$_{\rm ES}\rightarrow$NGSO$_{\rm SAT}$ & [UL] CFI & V-R-N-T & Constrained UKF with Doppler, Doppler rate, and acceleration & Tracking RMSE, convergence speed & [--] Sim \\ \hline

\cite{Zhang2024DopplerSignaturesEMI } & Any$_{\rm ES}\rightarrow$NGSO$_{\rm SAT}$ & [UL] CFI & V-R-N-T & Multi-VGR Doppler fusion, iterative single-pass localization & Geolocation RMSE, complexity & [C] Sim \\ \hline 

\cite{Amishima2026SingleGEOFOA} & Any$_{\rm ES}\rightarrow$GSO$_{\rm SAT}$ & [UL] CFI & V-R-N-T & Single-GSO FOA + temporal frequency differencing & Geolocation RMSE, theoretical error & [Ku] Ana+Sim \\ \hline

\cite{Sun2026SICDPDLEO} & Any$_{\rm ES}\rightarrow$NGSO$_{\rm SAT}$ & [UL] NBI  & V-R-N-T & Multi-source SIC-DPD + gradient optimization & Geolocation RMSE, runtime & [L] Sim+Real \\ \hline

\end{tabular}
\end{adjustbox}
\end{table*}

\subsubsection{Satellite-Motion-Based Geolocation}

When no second satellite or array is available, the satellite's own motion provides the geometry; successive frequency-of-arrival (FOA) and Doppler-rate observations over a pass constrain the emitter position. Kalantari et al.~\cite{Kalantari2016SingleSatelliteFoA} located narrowband uplink interference from the FOA observed by a single moving satellite, using a reference signal to compensate oscillator and orbital uncertainties. For ground emitters that interfere with the uplink of a LEO satellite, Shen et al.~\cite{Shen2023PassiveSingleSatelliteEMI} combined blind Doppler and Doppler-rate estimation with a constrained unscented Kalman filter (UKF), and Ding et al.~\cite{Ding2025DopplerAccelerationUKF} added Doppler acceleration and flexible altitude constraints to the same filter to improve convergence. For LEO, where Doppler varies rapidly, Zhang et al.~\cite{Zhang2024DopplerSignaturesEMI} extended virtual-ground-reference (VGR) Doppler processing with multi-reference fusion and iterative and sequential localization to reduce processing complexity. Even for GSO, where Doppler variations are much smaller, Amishima~\cite{Amishima2026SingleGEOFOA} achieved single-satellite FOA geolocation of ground sources of uplink interference by temporal frequency differencing with reference-station compensation of transponder frequency offsets, and showed through Monte Carlo simulation how its accuracy depends on the residual orbital motion. For multiple emitters, Sun et al.~\cite{Sun2026SICDPDLEO} estimated positions directly from multi-epoch observations with successive interference cancellation and direct position determination (SIC-DPD), tested aboard the Tianzhou-8 spacecraft for stationary emitters. These methods thus trade simultaneous observations for observation time.

\section{Interference Mitigation Techniques}  
\label{Sec_mitigation}

Interference mitigation reduces or eliminates the impact of interference that is present; in W$^{3}$H terms it is \emph{When}=R, triggered by measured interference, channel state, or a measured performance drop (rule \textbf{R1}).  

\subsection{Signal Processing Approaches} 

\subsubsection{Interference Cancellation and Signal Recovery Approaches}  

Cancellation estimates the interfering waveform and subtracts or separates it from the desired one, so its quality is bounded by how well the interferer can be estimated. Blind source separation needs no knowledge of the jammer. Sun et al.~\cite{sun2025kernel} modeled the limiter of a satellite uplink receiver as a post-nonlinear mixture and separated a multi-tone jammer with a kernel extension of fast independent component analysis (FastICA); at an interference-to-signal ratio (ISR) of 10~dB, the correlation between the recovered and transmitted signals rises from 0.41 with linear FastICA to 0.89. Li and Gao~\cite{li2026anti} validated dual-channel blind separation against single-tone jamming of a satellite downlink received at an ES on a USRP prototype and, for interference statistically dependent on the signal (e.g., repeater jamming), proposed a widely linear blind separation that reaches 20.2~dB output SIR at 10~dB SNR.  

Generative models reconstruct the desired signal rather than modeling the interferer. Adam et al.~\cite{adam2024diffusion} first recovered the downlink of LEO users under CFI from terrestrial BSs with a latent diffusion model that outperformed an attention-based CNN baseline, and then extended the approach to LEO-served ESIMs interfered by BSs, UAVs, high-altitude platforms (HAPs), and GSO satellites, combining Gaussian splatting with a stable diffusion model trained by soft actor–critic, which lowered the normalized mean-square error (NMSE) at 25~dB SNR to about $10^{-3}$, against $10^{-2}$ for the earlier diffusion model and $10^{-1}$ for regularized ZF (RZF)~\cite{adam2025gs3d}.

\subsubsection{Adaptive Filtering and Equalization}

Adaptive filtering suppresses interfering spectral components while preserving the desired SatCom signal. For DVB-S2 reception, Same et al.~\cite{Same2021DVBNotchMitigation} combined simplified Welch-based interference characterization with a chain of infinite impulse response (IIR) notch filters, adapted to mitigate multiple narrowband jamming tones while limiting signal degradation. Zambrano et al.~\cite{Zambrano2020AirborneSatcomFiltering} addressed co-site interference from the Inmarsat SwiftBroadband transmitter into the Iridium receiver of the same small aircraft, whose bands meet at 1626.5~MHz; in more than 1,000 calls with operational terminals 6~m apart, Iridium calls between 1616 and 1621~MHz were unaffected, whereas calls closer to the band edge were lost within 10--30~s or could not be held, and a notch filter on an SDR in the Iridium receive path, activated and tuned manually, suppressed the reproduced Inmarsat signal. Prakash et al.~\cite{prakash2014interference} estimated the spectrum of a transponder input from sub-Nyquist samples and removed the interfered sub-band directly in the compressed domain.

Transform-domain approaches offer alternatives when NBI spreads across conventional frequency bins. For NGSO-motivated orthogonal time-frequency space (OTFS) communications, Guo et al.~\cite{Guo2023OTFSEnergyConcentration} proposed DD energy concentration followed by selective zero-setting to suppress NBI from the co-frequency beams of other satellite systems via the Harris Hawk Optimization (HHO) algorithm, demonstrating improved reception performance. For single-carrier frequency-domain equalization (SC-FDE), Yun et al.~\cite{Yun2025FineFrequencyShift} estimated the NBI frequency, shifted the signal by a fine offset so that the interference fell on an FFT bin, nulled that bin, and shifted the signal back; in simulations over Gaussian and terrestrial multipath channels with SIRs of 5 and 0~dB, the bit-error rate (BER) with a spreading gain of 4 was nearly the same as without interference.

\begin{table*}
\caption{Comparison of interference mitigation techniques (Signal Processing Approaches).}
\label{tab:mitigation_SPA_summary}
\begin{adjustbox}{width=2\columnwidth}
\centering
\scriptsize
\renewcommand{\arraystretch}{1.15}
\begin{tabular}{|c|>{\arraybackslash}p{2.4cm}|l|c|>{\arraybackslash}p{5.8cm}|>{\arraybackslash}p{3.8cm}|l|}
\hline
\textbf{Ref.} &
\textbf{Scenario(s)} &
\textbf{RFI type} &
\textbf{W$^{3}$H} &
\textbf{Proposed Method(s)} &
\textbf{KPI(s)} &
\textbf{Eval.} \\
\hline

\multicolumn{7}{|l|}{\lightBG \textit{Interference Cancellation and Signal Recovery Approaches}} \\ \hline

{\cite{sun2025kernel}} & {Jammer$\rightarrow$SatCom$_{\rm SAT}$} & [UL] Jamming & {V-R-B-T} & {Kernel FastICA nonlinear blind separation} & {Correlation coefficients, SIR} & {[--] Sim} \\ \hline

{\cite{li2026anti}} & {Jammer$\rightarrow$SatCom$_{\rm ES}$} & [DL] {Jamming} & {V-R-G-T} & {Dual-channel and widely linear blind separation} & {BER, output SIR} & {[--] Sim+Testbed} \\ \hline

\cite{adam2024diffusion} & TN$_{\rm BS}\rightarrow$NGSO$_{\rm UT}$ & [DL] CFI & V-R-U-AI & Latent diffusion model (encoder, attention U-Net, decode) & NMSE, SER & [Ka] Sim \\ \hline

{\cite{adam2025gs3d}} & {Any$\rightarrow$NGSO$_{\rm ESIM}$} & [DL] {CFI} & {V-R-U-AI} & {Gaussian splatting + stable diffusion model} & {NMSE, BER} & {[Ka] Sim} \\ \hline

\multicolumn{7}{|l|}{\lightBG \textit{Adaptive Filtering and Equalization}} \\ \hline

\cite{Same2021DVBNotchMitigation} & Jammer$\rightarrow$SatCom$_{\rm UT}$ & [DL] Jamming & V-R-U-T & Simplified Welch PSD + adaptive IIR notch filters & Detection rate, SNR, BER & [L] Sim+Testbed \\ \hline

\cite{Zambrano2020AirborneSatcomFiltering} & GSO$_{\rm ESIM}\rightarrow$NGSO$_{\rm UT}$ & [DL] ACI & V-R-U-T & SDR notch filter in the Iridium receive path & Call continuity, ACI suppression & [L] Real+Testbed \\ \hline

{\cite{prakash2014interference}} & {Any$\rightarrow$SatCom$_{\rm SAT}$} & [UL] {NBI } & {V-R-B-T} & {Sub-Nyquist spectrum estimation + sub-band filtering} & {PFD-violation PoD, sub-band removal} & {[--] Sim} \\ \hline

\cite{Guo2023OTFSEnergyConcentration} & Any$\rightarrow$NGSO$_{\rm ES}$& [DL] {NBI, IBI } & V-R-U-T & DD energy concentration + cyclic zeroing via HHO & {BER vs.\ SNR } & [S] Sim \\ \hline

\cite{Yun2025FineFrequencyShift} & {Any$\rightarrow$SatCom}$_{\rm ES}$ & [DL] {NBI} & V-R-U-T & Fine frequency shift + FFT-bin nulling for SC-FDE  & Frequency RMSE, BER & {[S]} Sim \\ \hline

\multicolumn{7}{|l|}{\lightBG \textit{Link Adaptation and Robust Waveforms}} \\
\hline
{\cite{xia2025frequency}} & {Jammer$_{\rm SAT}\rightarrow$NGSO$_{\rm ES}$} & [DL] {Jamming } & {V-R-N-TAI} & {Jamming-correlation-guided Q-learning AFH} & {Outage probability, switching count} & {[--] Ana+Sim} \\ \hline

\cite{gao2026dynamic} & Jammer$\rightarrow$NGSO$_{\rm UT}$ & [DL] Jamming & V-R-N-T & Subband pruning, Hopping Rate Control, MNHZ  & Outage probability, throughput & [--] Ana+Sim \\ \hline

{\cite{wang2026software}} & {NGSO$\leftrightarrow$TN}   & [DL/UL] {WBI} & {V-R-N-TAI} & {SDWs + knowledge-graph framework } & {BER/SER vs.\ SINR} & {[--] Sim} \\ \hline

\end{tabular}
\end{adjustbox}
\end{table*}
\subsubsection{Link Adaptation and Robust Waveforms} 

Operationally, the first response of a commercial link to interference is ACM~\cite{bischl2010adaptive}; lowering the ModCod converts an SINR loss into a rate loss rather than an outage and buys time for countermeasures. A strong jammer, however, can push the SINR below the threshold of the most robust ModCod, so the link must instead move away from it in frequency~\cite{Pirayesh2022Jamming}. Xia et al.~\cite{xia2025frequency} derived, with stochastic geometry, the conditional outage probabilities between adjacent time slots caused by jammer satellites on fixed orbits that attack the LEO downlink to an ES and used this temporal correlation of jamming to steer the Q-learning exploration, proposing a temporal-correlation-of-jamming adaptive frequency hopping (TCJ-AFH) strategy, which lowered outage and switching relative to plain Q-learning. Where Xia et al. learned which band to hop to, Gao et al.~\cite{gao2026dynamic} combined subband pruning by sensing, a shorter dwell than the jammer retuning delay for links with low SINR, and mixed no-hit-zone (MNHZ) sequences under reactive jamming and fixed-band terrestrial emitters that hit the NGSO downlink to UTs to keep the outage near the interference-free bound. The waveform itself can be reconfigured; Wang et al.~\cite{wang2026software} proposed software-defined waveforms (SDWs) for ISTNs, where the NGSO and terrestrial links interfere with each other, selected by a knowledge graph and switched when the measured SINR or interference power crosses a threshold; however, only the error rates of the candidate waveforms were simulated, with the interference modeled as wideband noise, not the switching itself.

\subsection{Spatial Processing Approaches} 
\subsubsection{Transmit Beamforming and Precoding}
\label{sec:tx_precoding}
 
In W$^3$H terms, precoding is source-based (S) when the victim's channel can be estimated locally, and coordinated (C) when this channel information is exchanged between systems. Across systems, a victim rarely reports its channel to the interferer, so the CSI is shared by coordination, estimated from the victim's own transmissions, or replaced by statistical or geometric knowledge (Section \ref{sec:avoid_beam_precod}).  

When the victims can cooperate, the other system can null their location from measurement instead. Between satellite and TN systems, Jia et al.~\cite{Jia2025DetNull} let satellite UTs (victims) transmit beacons from which the BS detects them and estimates their channels before regularized transmit nulling; in a ray-traced rural scenario at 10~GHz, the fraction of detected terminals above an INR of $-6$~dB fell from about 20\% to 8\%. Learning can reduce the computation of such designs; Camana et al.~\cite{Camana2025GCW} considered a LEO satellite that shares the spectrum of a TN and also senses a target, under an INR threshold of $-10$~dB at the UE, where a CNN trained offline on benchmark solutions predicted the power allocation of the rate-splitting multiple access (RSMA) private streams, and the common precoder was obtained with semidefinite relaxation. The proposed scheme achieved 99.9\% of the sum rate of a successive convex approximation (SCA)-based benchmark with a 97.3\% reduction in computational time. Between satellite systems, Xie et al.~\cite{XieDing2023SysJ} considered the mutual CFI between two co-frequency LEO satellites, where one satellite uses a fixed multibeam antenna and the other a digital beamforming (DBF) array, and jointly designed the beamforming and power control from instantaneous or statistical CSI, which achieved a higher capacity than the conventional seven-color reuse scheme.

\subsubsection{Receive Beamforming}

Victim-side beamforming spatially suppresses the measured interference, which makes it the main defense against non-cooperative sources. Its reference is the minimum variance distortionless response (MVDR) beamformer~\cite{van2002}, usually implemented as sample matrix inversion (SMI), which nulls the interferer present in the SCM $\hat{\mathbf{R}}$ of $L$ antenna snapshots while preserving the desired direction $\vartheta_0$.  At an NGSO UT that receives CFI from another satellite system, learning can remove the need for interference channel knowledge; Saifaldawla et al. first introduced the attention-based blind beamformer (AttBF)~\cite{Saifaldawla2025attention}, which uses the SCM as input and reached a mean output SINR of 12.09--12.13~dB against 12.18~dB for perfect-CSI ZF and $-16.4$~dB for SMI with as many snapshots as antennas, with about 4.5~$\mu$s inference latency; their Mamba-based beamformer outperformed ZF under imperfect CSI and SMI with few snapshots~\cite{saifaldawla2025smartut}, and FedSatBF~\cite{Saifaldawla2026FedSatBF} makes such receive beamformers collaborative: vehicular UTs (VUTs) train AttBF locally and a satellite aggregates the models by conventional federated-averaging (FedAvg), within a small coherence time, staying within 0.1~dB of ZF and generalizing to VUTs that did not participate in the training. To lower the cost at the UT, Saifaldawla et al.~\cite{Saifaldawla2026Codebook} pruned AttBF outputs into a codebook with K-means and let an attention classifier select the codeword from the SCM; the mean SINR reached 11.22~dB, against 6.96~dB for a discrete Fourier transform (DFT) codebook with exhaustive search and 11.29~dB for ZF, with about 20 times faster selection.

For on-board applications, Chen et al.~\cite{chen2024fast} derived a fast phase-only nulling algorithm against terrestrial uplink interference at NGSO satellites, equipped with large arrays and few RF chains, based on a majorization--minimization (MM) framework with a closed-form Karush–Kuhn–Tucker (KKT) step, which outperformed SoTA methods at significantly lower runtime complexity. Moya Caceres et al.~\cite{moyacaceres2025null} shaped the nulls of an NGSO satellite array using the probability density of a terrestrial interferer's location, yielding better mitigation than deterministic nulls under location uncertainty. Luo et al.~\cite{luo2025interference} developed an angle-reciprocal interference suppression scheme for the receiving array of a transparent multibeam satellite that reconstructs the interference-plus-noise covariance matrix to estimate the desired signal's DOA under multi-beam coverage and remained robust with few snapshots. Meral and Karahan~\cite{Meral2026AdaptiveDOATracking} combined 2D MUSIC, Kalman tracking of the jammer direction, and a generalized sidelobe canceller (GSC) with normalized least mean square (NLMS) adaptation for LEO uplinks; the output SINR dropped near zenith, but the BER stayed bounded. These designs are limited by mismatch in the desired direction, the covariance, or the interferer position; robust designs bound it~\cite{luo2025interference,moyacaceres2025null}, whereas learned designs avoid explicit estimates by mapping the SCM directly to weights~\cite{Saifaldawla2025attention}.

\begin{table*}
\caption{Comparison of interference mitigation techniques (Spatial Processing Approaches).}
\label{tab:mitigation_SPPA_summary}
\begin{adjustbox}{width=2\columnwidth}
\centering
\scriptsize
\renewcommand{\arraystretch}{1.15}
\begin{tabular}{|c|>{\arraybackslash}p{2.6cm}|l|c|>{\arraybackslash}p{5.9cm}|>{\arraybackslash}p{3.8cm}|l|}
\hline
\textbf{Ref.} &
\textbf{Scenario(s)} &
\textbf{RFI type} &
\textbf{W$^{3}$H} &
\textbf{Proposed Method(s)} &
\textbf{KPI(s)} &
\textbf{Eval.} \\
\hline

\multicolumn{7}{|l|}{\lightBG \textit{Transmit Beamforming and Precoding}} \\
\hline

\cite{Jia2025DetNull} & TN$_{\rm BS}\rightarrow$NGSO$_{\rm UT}$ & [DL] CFI  & C-R-N-T & Beacon detection, CSI estimation, transmit nulling & NGSO-UT INR,  TN-UE SNR & [X] Sim \\ \hline

\cite{Camana2025GCW} & NGSO$_{\rm SAT}\rightarrow$TN$_{\rm UE}$ & [DL] CFI & C-R-N-TAI & CNN power allocation + semidefinite-relaxation precoder  & Sum rate, beam pattern gain, runtime & [Ka] Sim \\
\hline

\cite{XieDing2023SysJ} & NGSO$_{\rm SAT}\leftrightarrow$NGSO$_{\rm SAT}$ & [DL/UL] CFI & C-R-N-T & Beamforming and power control (iCSI and sCSI) & Sum rate & [--] Sim \\
\hline

\multicolumn{7}{|l|}{\lightBG \textit{Receive Beamforming}} \\ \hline

\cite{saifaldawla2025smartut} & NGSO$_{\rm SAT}\rightarrow$NGSO$_{\rm UT}$ & [DL] CFI & V-R-U-AI & MambaBF model on signal input and -SINR loss  & Output SINR & [Ku] Sim \\ \hline

\cite{Saifaldawla2025attention} & NGSO$_{\rm SAT}\rightarrow$NGSO$_{\rm UT}$ & [DL] CFI  & V-R-U-AI & AttBF model on SCM input and -SINR loss & Output SINR, inference time & [Ku] Sim \\ \hline

\cite{Saifaldawla2026Codebook} & NGSO$_{\rm SAT}\rightarrow$NGSO$_{\rm UT}$ & [DL] CFI & V-R-U-AI & AttBF + K-means codebook + attention codeword classifier & Mean SINR, inference time & [Ku] Sim \\ \hline

\cite{Saifaldawla2026FedSatBF} & NGSO$_{\rm SAT}\rightarrow$NGSO$_{\rm UT}$ & [DL] CFI & V-R-N-AI & FedAvg: AttBF trained on VUTs; aggregated on-board& Global SINR, generalization & [Ku] Sim \\ \hline

\cite{chen2024fast} & TN$\rightarrow$NGSO$_{\rm SAT}$ & [UL] CFI  & V-R-B-T & Phase-only beam nulling via MM + closed-form KKT & Null depth, runtime complexity & [Ku] Sim \\ \hline

\cite{moyacaceres2025null} & TN$\rightarrow$NGSO$_{\rm SAT}$ & [UL] Any RFI & V-R-B-T & Null shaping with RFI-location stochastic optimization & Capacity vs.\ location uncertainty & [Ka] Ana+Sim \\ \hline

\cite{luo2025interference } & Any$\rightarrow$NTN$_{\rm SAT}$ & [UL] CFI & V-R-B-T & Angle reciprocal interference suppression scheme & Output SINR vs.\ SNR, pointing error & [--] Sim \\ \hline

\cite{Meral2026AdaptiveDOATracking } & Jammer$\rightarrow$NGSO$_{\rm SAT}$ & [UL] Jamming & V-R-B-T & 2D MUSIC + Kalman tracking + GSC-NLMS & DOA Tracking error, SINR, BER & [X] Sim \\ \hline

\multicolumn{7}{|l|}{\lightBG \textit{Joint and Cooperative Beamforming}} \\
\hline

\cite{LinM2018JSAC} & GSO$\leftrightarrow$TN & [DL] CFI   & {C-R-N-T} & Gateway-coordinated joint satellite and BS beamforming & Transmit power, secrecy rate & [mmW] Sim \\
\hline

\cite{Yin2023TWC} & GSO$_{\rm SAT}\rightarrow$TN$_{\rm UE}$ & [DL] CFI   & {C-R-N-T} & Coordinated and cooperative RSMA joint beamforming & Max-min rate & [Ka] Sim \\
\hline

\cite{Kim2025TWCrsma} & NGSO$_{\rm SAT}\rightarrow$TN$_{\rm UE}$ & [DL] CFI  & {C-R-N-T} & Distributed rate-splitting precoding without CSIT sharing & Sum SE & [Ka] Sim \\
\hline

\cite{Dong2024OptimizationDRLIRS} & Jammer$\rightarrow$NGSO$_{\rm UT}$ & [DL] Jamming & V-R-G-AI & DRL for joint BS beamforming and RIS phase control & Weighted sum rate, SINR & [--] Sim \\ \hline

\cite{Pala2025FedISAC} & GSO$_{\rm SAT}\rightarrow$TN$_{\rm UE}$ & [DL] CFI & C-R-N-AI & F-DRL for joint satellite/BS beamforming and RIS phases & Sum rate, sensing SINR & [Ka] Sim \\ \hline

{\cite{qian2024collaborative}} & {Jammer$\rightarrow$NTN$_{\rm SAT}$} & [UL] {Jamming} & {V-R-B-T} & {Phased-array nulling + ISL-assisted adaptive cancellation} & {BER vs.\ JSR, null depth} & {[--] Sim} \\ \hline

\cite{Zhang2026MultiSatelliteAntiJamming} & Jammer$\rightarrow$NGSO$_{\rm SAT}$ & [UL] Jamming & V-R-B-T & Cooperative DOA estimation, localization, and nulling & DOA/position RMSE, JSR vs.\ JNR  & [L] Sim \\ \hline

\end{tabular}
\end{adjustbox}
\end{table*}
\subsubsection{Joint and Cooperative Beamforming}
\label{Sec_mitigation_joint}

Joint spatial optimization coordinates several satellites, terrestrial nodes, or RISs, instead of a single beamformer. Lin et al.~\cite{LinM2018JSAC} jointly optimized the beamformers of a GSO satellite (primary) and a BS (secondary), with a GW acting as control center, to minimize the total transmit power subject to the QoS of the terrestrial UEs and the secrecy rates of the satellite UTs; the two downlinks interfere with each other, and the BS signal that reaches the satellite UTs also degrades the eavesdroppers. Yin and Clerckx~\cite{Yin2023TWC} considered a GSO multibeam satellite and a TN BS sharing a downlink band, where the satellite interferes with the TN UEs while the satellite users, located outside the BS coverage, see no BS interference. They compared coordinated (CSI-sharing) and cooperative (CSI- and data-sharing) RSMA; cooperation outperformed coordination, mainly at low BS power, and both outperformed space-division multiple access (SDMA) and non-orthogonal multiple access (NOMA) baselines. Kim et al.~\cite{Kim2025TWCrsma} addressed the same interference from a LEO satellite to the TN UEs in its footprint with a distributed rate-splitting precoding that avoids sharing CSI at the transmitters (CSIT) between the satellite and the BS by decoupling the SE optimization, at a loss of about 2--7\% in sum SE against coordinated rate splitting at 30~dB SNR.

RISs add phases to the joint problem. Dong et al.~\cite{Dong2024OptimizationDRLIRS} considered an RIS-aided LEO satellite and a TN BS that share a downlink band while a smart jammer attacks both the TN UE and the satellite UTs; they jointly adapted the BS beamformers, which control the CFI at the satellite UTs, and the RIS phases, which help suppress the jamming. Their optimization-driven DRL approach improved the weighted sum rate of TN and satellite UTs and convergence over baseline learning strategies. For an ISAC-enabled ISTN, Pala et al.~\cite{Pala2025FedISAC} considered a GSO satellite that interferes with the UEs of a terrestrial BS that shares its Ka-band downlink; the satellite and the BS acted as federated DRL (F-DRL) agents, aggregated at the gateway, and jointly set their beamformers and the RIS phases to maximize the sum rate under sensing-SINR and power constraints, with the RIS improving performance by 54.2\% over random phases and 76.8\% over no RIS.

{Several satellites can also cooperate against jamming. Qian et al.~\cite{qian2024collaborative} let a second satellite forward its copy of an uplink jamming signal over an ISL, so that the first satellite could cancel the residue that its phased-array null left under pointing errors.} For reactive LEO uplink protection, Zhang et al.~\cite{Zhang2026MultiSatelliteAntiJamming} exchanged per-satellite root-MUSIC jammer bearings over ISLs, localized the jammer cooperatively, and applied on-board LCMV beamforming, which gave 30.71--60.82~dB jamming suppression at jamming-to-noise ratios (JNRs) of 0--10~dB. These simulation-only results leave multi-operator coordination and in-orbit validation open.

\subsection{Adaptive Resource Management}  

\begin{table*}
\caption{Comparison of interference mitigation techniques (Resource Management Approaches). }
\label{tab:mitigation_RRM_summary}
\begin{adjustbox}{width=2\columnwidth}
\centering
\scriptsize
\renewcommand{\arraystretch}{1.15}
\begin{tabular}{|c|>{\arraybackslash}p{2.6cm}|l|c|>{\arraybackslash}p{6.2cm}|>{\arraybackslash}p{4.4cm}|l|}
\hline
\textbf{Ref.} &
\textbf{Scenario(s)} &
\textbf{RFI type} &
\textbf{W$^{3}$H} &
\textbf{Proposed Method(s)} &
\textbf{KPI(s)} &
\textbf{Eval.} \\
\hline
\multicolumn{7}{|l|}{\lightBG \textit{Adaptive Power Control}} \\
\hline

\cite{Gu2022TWC} & NGSO$_{\rm SAT}\rightarrow$GSO$_{\rm ES}$ & [DL] CFI  & {C-R-N-T} & Cooperative beam power and queue-aware scheduling & {GSO-ES SINR, LEO throughput, backlog} & [Ka] Sim \\
\hline

\cite{Xu2024Acta} & NGSO$_{\rm SAT}\rightarrow$GSO$_{\rm ES}$ & [DL] CFI  & {S-R-B-AI} & PPO long-term beam power allocation & Weighted sum rate, computation time & {[Ka]} Sim \\
\hline

\cite{Ngo2026QuantumRL} & NGSO$_{\rm SAT}\rightarrow$GSO$_{\rm ES}$ & [DL] CFI & {S-R-B-AI} & Quantum DDPG for beam size and power & LEO SE, GSO-user SINR & [--] Sim \\ \hline

\cite{Khan2023TWC} & NGSO$_{\rm SAT}\rightarrow$GSO$_{\rm ES}$ & [DL] CFI  & {S-R-B-T} & Power and subcarrier allocation under interference temperature & Sum rate & [Ka] Sim \\
\hline

\cite{Lagunas2015VTC} & {SatCom$_{\rm UT}\rightarrow$TN$_{\rm FS}$} & [UL] CFI  & {C-R-N-T} & Database, gradient, and one-bit-feedback uplink PC & Transmit power, rate, received interference & [Ka] Sim \\
\hline

\cite{alsenwi2026hybrid} & NGSO$\leftrightarrow$TN & [DL] CFI & C-R-N-AI & Joint satellite and BS power allocation (WOA + CNN) & Average user rate, power prediction error & [S] Sim \\ \hline

\cite{Hu2026LEMAPPO} & NGSO$\leftrightarrow$TN & [DL] CFI & C-R-N-AI & LLM-guided multi-agent PPO with retrieval in RSMA  & EE, outage, age of information & [L] Sim \\ \hline

\multicolumn{7}{|l|}{\lightBG \textit{Adaptive Carrier and Channel Allocation }} \\
\hline

\cite{cho2023multiagent} & NGSO$_{\rm UT}\rightarrow${TN$_{\rm FS}$} & [UL] CFI  & {S-R-N-AI} & Multi-Agent DQN for interference-aware channel allocation & Aggregate interference, 5th-percentile SINR & [Ka] Sim \\
\hline

\cite{zhao2025joint} & NGSO$_{\rm SAT}\rightarrow$GSO$_{\rm ES}$ & [DL] CFI  & {S-R-N-AI} & DRL for channel/power allocation and beam management & System throughput, SE, GSO-user SINR & {[--]} Sim$^\dagger$ \\
\hline

\cite{dynamic2023downlink} & NGSO$_{\rm SAT}\rightarrow$NGSO$_{\rm UT}$ & [DL] CFI  & {V-R-N-AI} & DQN for dynamic downlink frequency-block allocation & Average throughput, collision rate & [C] Sim  \\
\hline

\multicolumn{7}{|l|}{\lightBG \textit{Adaptive Satellite Diversity and Handover}} \\
\hline

\cite{he2024collaborative} & GSO$_{\rm SAT}\rightarrow$NGSO$_{\rm UT}$ & [DL] CFI  & {V-R-N-TAI} & Rate-triggered SAT-UT regrouping + PPO-based pointing & LEO UT rate, worst-case GSO UT rate & {[Ka]} Sim \\
\hline

\cite{voicu2024handover} & NGSO$_{\rm SAT}\rightarrow$NGSO$_{\rm UT}$ & [DL] CFI  & {V-R-N-T} & SINR-triggered Handover + max-visibility handover & SE, delay, handover rate & {[Ka]} Sim$^\dagger$ \\
\hline

{\cite{wang2021deep}} & {NGSO$_{\rm SAT}\rightarrow$NGSO$_{\rm SAT}$} & [UL] {CFI}  & {V-R-U-AI} & {DQN handover agent at each UT} & {Handover count/failures, average SNR/INR} & {[Ku/Ka] Sim} \\ \hline

{\cite{han2020spatial }} & {Jammer$_{\rm SAT}\rightarrow$NGSO$_{\rm SAT}$} & [ISL] {Jamming} & {V-R-B-TAI} & {Stackelberg game + DRL routing + Q-learning switching} & {Routing cost, convergence} & {[--] Sim} \\ \hline

\cite{silvirianti2026combating} & Jammer$_{\rm UAV}\rightarrow$NGSO$_{\rm SAT}$ & [ISL] Jamming & V-R-N-AI & Quantum adversarial DRL routing (zero-sum Markov game) & Jamming success rate, QoS, delay & [--] Sim \\ \hline

\end{tabular}
\end{adjustbox}
\end{table*}

\subsubsection{Adaptive Power Control}
\label{sec:power_control}

{Following rule \textbf{R1}, PC computed only from geometry, range, or interference models is reviewed in Section~\ref{sec:avoid_power}; this subsection covers schemes driven by estimated CSI or feedback.}

For GSO--NGSO coexistence with multibeam LEO payloads, the power becomes a vector across beams. Gu et al.~\cite{Gu2022TWC} jointly optimized the beam power and scheduling of cooperative LEO beams subject to a minimum SINR at the GSO users. Xu et al.~\cite{Xu2024Acta} avoided such iterative solutions with proximal policy optimization (PPO), which maximizes the long-term LEO weighted sum rate under an interference threshold at the GSO users; it reached the highest LEO throughput among the compared schemes with a significantly shorter computation time. Ngo et al.~\cite{Ngo2026QuantumRL} trained a quantum deep deterministic policy gradient (DDPG) agent on a simulated quantum backend to set the LEO beam sizes and powers under GSO-user SINR constraints, frequency reuse, and residual Doppler, and translated the policy into a classical network for on-board use, which kept about 85\% of the spectral efficiency of the quantum agent. Khan et al.~\cite{Khan2023TWC} added rate splitting and jointly optimized the beam power, the RSMA power allocation, and the resource-block user assignment under an interference-temperature constraint toward the GSO users, assuming perfect CSI.

Between satellite and TNs, Lagunas et al.~\cite{Lagunas2015VTC} studied a cognitive Ka-band uplink, in which FSS terminals must keep their aggregate interference below an INR of $-10$ dB at terrestrial FSs, and showed that the achievable rate increases with the amount of information available about the interference channels toward the FS receivers, ranging from a conservative database-based allocation to an optimal gradient-based control, with a one-bit feedback variant in between. Alsenwi et al.~\cite{alsenwi2026hybrid} jointly set the powers of a LEO satellite and terrestrial BSs that share an S-band downlink and interfere with each other's users; a WOA found near-optimal allocations offline, and a CNN trained on them predicted the powers online with almost the same sum rate as WOA. Hu et al.~\cite{Hu2026LEMAPPO} considered the same mutual interference between a LEO satellite and terrestrial BSs that share the L-band time--frequency resources in underlay mode; the satellite and the BSs allocated their powers and rate-splitting rates with multi-agent PPO, guided by a large language model with retrieval-augmented generation that proposes actions and shapes rewards, and the energy efficiency rose by up to 28.5\% over plain multi-agent PPO under outage and age-of-information constraints.

\subsubsection{Adaptive Carrier and Channel Allocation} 
\label{Sec_mitigation_channel}

Recent work increasingly employs DRL to derive carrier and channel allocation policies through continuous interaction with the dynamic radio environment. Cho et al.~\cite{cho2023multiagent} introduced a multi-agent DRL framework for interference-aware uplink channel allocation in multibeam LEO networks, limiting the interference from LEO UTs into FS incumbents. Ordering agents from highest to lowest interference impact improved learning stability while surpassed conventional greedy graph-coloring baselines. It reduced the interference at the incumbent by 16.06~dB relative to fixed allocation, close to the 17.74~dB of an exhaustive search. Zhao et al.~\cite{zhao2025joint} examined joint beam management and resource allocation for GSO–LEO spectrum sharing by combining model-based and model-free DRL. The model-based component uses attention mechanisms to coordinate beam hopping and pointing, thereby suppressing beam-level interference, while the model-free component jointly optimizes channel allocation and transmit power for user-level interference-aware sharing. Simulations showed substantial throughput gains, underscoring the value of tightly coupling channel allocation with beam control and power adaptation. For coexistence among multiple LEO constellations, Yun et al.~\cite{dynamic2023downlink} studied dynamic downlink interference management without inter-operator signaling. The DQN-based scheme attained near-optimal performance, illustrating the viability of distributed learning for inter-constellation spectrum sharing.

\subsubsection{Adaptive Satellite Diversity and Handover}  
\label{Sec_mitigation_div}
 
Here, we cover only satellite diversity triggered by a measured degradation. {In a GSO--LEO downlink where GSO users receive interference from LEO satellites and LEO users from both GSO and other LEO satellites, He et al.~\cite{he2024collaborative} regrouped the serving satellites of LEO users when the minimum user rate falls below a threshold and refined the user antenna pointing with a PPO agent; breaking such in-line alignment also raised the lowest GSO user rate, without coordination with the GSO operator.} {Voicu et al.~\cite{voicu2024handover} compared an SINR-triggered handover rule, which switches a ground station to the closest satellite when its SINR falls 3~dB below a reference level, with geometric strategies across five NGSO constellations, with the UT receiving downlink interference from the other constellations; the measured trigger gave the best trade-off for large LEO constellations and is recommended under strong inter-constellation interference, although the study focuses on handover rather than interference.}  

Wang et al.~\cite{wang2021deep} let each UT of a victim LEO constellation act as a DQN agent that selects its serving satellite from the uplink SNR, the uplink INR caused by an interfering LEO constellation (OneWeb- and Starlink-like, respectively), the visibility time, and the satellite load; the UT made over 21\% fewer handovers than five benchmarks, with no handover failures, at a slightly higher average INR ($-11.69$~dB) than the minimum-INR rule ($-12.13$~dB). Against jamming, Han et al.~\cite{han2020spatial} modeled a space-based jammer and the user as players of a Stackelberg game; DRL built a set of feasible routes across two polar constellations, and Q-learning switched among them when the measured routing cost rose, which lowered the routing cost relative to baselines based on DQN only. Silvirianti et al.~\cite{silvirianti2026combating} extended the game to an AI-driven UAV jammer that selects its trajectory, power, and target links, and trained the routing agent with quantum adversarial DRL in a zero-sum Markov game on a quantum simulator; the jamming success rate fell to 2\%, against 3\% with classical adversarial DRL and 6\% with random routing.

\section{Open Challenges and Future Directions} 
\label{Sec_future}

We first summarize the research gaps that emerge from the comparison tables and, to the best of our knowledge, remain open, then discuss the practical challenges of interference management and those specific to learned methods, and close with promising research directions.

\subsection{Research Gaps} 
\label{Sec_future_gaps}

\noindent
\textbf{Disconnected lifecycle phases.} Avoidance, detection, analysis, and mitigation are rarely connected: mitigation is triggered by SINR, rate, or CSI rather than by the output of a detector or classifier, and avoidance rarely uses what detection and analysis reveal about real interferers. For jamming, we found no work that triggers a user's LEO handover once jamming is detected; and the only jamming-triggered switching re-routes traffic between satellites~\cite{han2020spatial, silvirianti2026combating}.

\noindent
\textbf{Measured evidence.} Few of the reviewed works use radio hardware or operational data, and almost none of them address avoidance or mitigation; results in these two phases rest on parameters from filings and simulated geometry and are best read as upper bounds until testbeds with real payload constraints and in-orbit trials confirm them. Measured geolocation results exist for GSO uplinks~\cite{zhou2017influence,Wu2018TDOAFDOALTA}, but for NGSO satellites there is only one in-orbit test with stationary emitters~\cite{Sun2026SICDPDLEO}, and measured evidence for mitigation is limited to filtering and blind separation, mostly in laboratory SDR setups~\cite{Same2021DVBNotchMitigation,li2026anti,Zambrano2020AirborneSatcomFiltering}.

\noindent
\textbf{Aggregate and multi-operator interference.} Several works already limit the aggregate interference from the many emitters of one system, e.g., satellites~\cite{jalali2024downlink,ChenLuo2026DistributedCooperativeBF}, terminals~\cite{Lagunas2015VTC,cho2023multiagent}, or BSs~\cite{Lagunas2020Access}. The regulatory concern, however, is the aggregate of several systems: two co-channel D2D constellations already exceeded a receiver-specific reference limit at a terrestrial UE in simulation~\cite{Taha2026PFD}, yet the FCC NGSO rules set no aggregate limit, and Resolution~76 relies on consultation among operators (Section~\ref{subsec:reg_gso_ngso}). We found no method that apportions an aggregate budget among operators dynamically, from geometry, traffic, and policies that they keep confidential~\cite{Abe2026Policy}.

\noindent
\textbf{Compliance with statistical protection criteria.} Protection criteria are statistical (EPFD levels with allowed percentages of time, or time-averaged throughput degradation and unavailability), whereas most avoidance and mitigation designs, model-based or learned, enforce an instantaneous or average interference constraint at known receivers. Only a few designs are evaluated against the criteria themselves~\cite{jalali2023ojvt,min2026coexistence,lin2026limiting}.

\noindent
\textbf{NGSO victims and D2D.} Detection and analysis concentrate on GSO terminals and GSO uplinks; detection at handsets and of uplink interference into NGSO satellites is almost unexplored, while the international criteria that protect terrestrial users from D2D are still under study for WRC-27~\cite{ITU_WRC23_2023,Hussein2025D2D_EU}.

\noindent
\textbf{Attribution of non-cooperative sources.} Carrier identification names cooperative emitters only~\cite{etsi_cid,itu_s2062}; evidence against unregistered emitters or jammers rests on characterization and geolocation; learned emitter identification can already reject transmitters it was not trained on~\cite{IriSigSpoof2026}, but only at ground receivers authenticating satellite downlinks; it has not been applied to ground interferers received by the satellite, nor used to link repeated incidents to the same unknown emitter.

\noindent
\textbf{Open data and reference scenarios.} Public interference data remain few and narrow: a TLE-driven NGSO-to-GSO downlink set~\cite{Saifaldawla2024GenAI}, two NGSO-to-NGSO downlink sets~\cite{Saifaldawla2025attention,Yang2026Agon}, and Iridium captures with emulated jamming~\cite{smailes2024sticky } or spoofing~\cite{IriSigSpoof2026 }. None cover uplink interference into NGSO satellites, D2D links, or measured interference into broadband Ku/Ka links. Shared reference scenarios and measured captures would benefit model-based and learned methods alike, since each work currently compares against benchmarks of its own choice.

\subsection{Interference Management Challenges}
\label{sec:future_challenges}

\subsubsection{Trade-off Considerations}
The techniques of Sections~\ref{Sec_avoidance}--\ref{Sec_mitigation} protect the victim at the cost of a resource of the system that applies them: tilting and beam switch-off reduce NGSO coverage at low latitudes~\cite{Li_OneWeb2021}, band splitting reduces throughput~\cite{Braun19}, and switching off terrestrial BSs near an ES reduces cellular coverage~\cite{Lagunas2020Access}. The outcome also depends on the protection criterion: replacing an INR threshold with the FCC degraded-throughput criteria let a secondary system deliver up to 31\% more throughput while meeting the FCC criteria~\cite{min2026coexistence}. Choosing a technique therefore means choosing which resource to give up and which criterion to meet.

\noindent
\textbf{Performance vs.\ complexity:} Decisions must be computed while the geometry is still valid, from seconds for satellite selection~\cite{min2026coexistence} to milliseconds for instantaneous CSI, a deadline that iterative SCA or semidefinite-relaxation solvers may miss in large constellations. Trained policies reduce a decision to a forward pass at near-optimal performance, as for PPO-based power allocation~\cite{Xu2024Acta}, a CNN-based RSMA design that reached 99.9\% of the sum rate of an SCA benchmark with 97.3\% less computation time~\cite{Camana2025GCW}, and a sequential multi-agent DQN close to exhaustive search~\cite{cho2023multiagent}, but they must be retrained when the constellation, the traffic, or the protection criterion changes.

\noindent
\textbf{Latency vs.\ accuracy:} On-ground processing has complete information and unconstrained computation but acts only after a round trip through the satellite, about 500~ms for GSO~\cite{maral2020satellite}; on-board processing responds faster under strict power limits, which motivates low-complexity designs such as phase-only nulling~\cite{chen2024fast}. For LEO, instantaneous CSI is outdated within the control loop, and a victim in another system cannot report it, so designs based on average or statistical CSI~\cite{jalali2024downlink,Zheng2025MultiSatelliteRIS} or ephemeris~\cite{Kang2024ICC,jalali2026direct} trade accuracy for robustness.

\noindent
\textbf{Generality vs.\ specificity:} Solutions tuned to one constellation, band, or traffic pattern lose performance elsewhere. Look-aside costs little in a large constellation but noticeably reduces the throughput of a small one~\cite{tonkin2018newspace,lin2026limiting}, and it no longer protects the victim when many operators share a band~\cite{suilmann2021dense}. Learned policies show the same limitation: a pointing policy trained for one user and applied to fifteen achieved a lower rate than per-user optimization~\cite{he2024collaborative}.

\noindent
\textbf{Centralized vs.\ distributed:} Centralized designs protect more efficiently; cooperative RSMA with CSI and data sharing outperformed coordination with CSI sharing only~\cite{Yin2023TWC}. They require information that usually belongs to another operator, however, and their complexity grows with the constellation. Distributed designs come close with less information: distributed rate splitting stayed within about 2--7\% of the coordinated design without sharing CSIT~\cite{Kim2025TWCrsma}, splitting the GSO protection limit among satellites cost 8.58\% of the LEO sum rate~\cite{ChenLuo2026DistributedCooperativeBF}, and DQN-based frequency allocation came close to the optimum without inter-operator signaling~\cite{dynamic2023downlink}.

\noindent
\textbf{Proactive vs.\ reactive:} Proactive techniques are efficient when interference is predictable from geometry, as for user association that avoids predicted in-line zones~\cite{jalali2026direct}; reactive techniques are necessary when it is not, e.g., against jammers or unexpected emissions, or when the degradation is observed before its cause is known, as for satellite regrouping triggered when the minimum LEO user rate falls below a threshold~\cite{he2024collaborative}. Practical systems may therefore need both: a proactive layer for the predictable part of the interference and a reactive layer, supported by detection, for the rest.

\subsubsection{Implementation Challenges} \mbox{}

\noindent
\textbf{Hardware constraints:} Most reviewed algorithms assume ideal hardware. In practice, per-feed power limits restrict the redistribution of power among beams, large arrays with few RF chains allow only phase control~\cite{chen2024fast}, and hybrid analog--digital architectures reduce the spatial degrees of freedom. Multi-beam precoding also requires phase-coherent transmission, which needs explicit frequency and phase compensation between two transponders in a precoding demonstration~\cite{Krivochiza2021Access} and becomes harder across satellites and systems with long, variable delays. Small satellites have strict power and thermal budgets, and techniques that assume a steerable array at the terminal cannot be applied to most D2D handsets.

\noindent
\textbf{Parameter sensitivity:} Performance depends on quantities known only approximately, such as ES locations~\cite{jalali2024downlink}, interferer positions, ephemeris, channel phase~\cite{Yin2023TWC}, and antenna sidelobes~\cite{hills2023sidelobe}. Robust designs usually address one uncertainty at a time and pay for it with transmit power~\cite{jalali2024downlink} or with spatial degrees of freedom.

\noindent
\textbf{Convergence and interdependencies:} Decomposition can speed up convergence~\cite{Gu2022TWC}, but alternating optimization and SCA at best converge to a stationary point, with no bound on the number of iterations or on the solution quality. A technique applied to one link also changes the interference seen by others, sometimes beneficially~\cite{he2024collaborative}, so techniques that act on the same resources should be designed jointly~\cite{zhao2025joint}; when several systems adapt independently, their adaptations can oscillate instead of converging.

\subsection{AI-Specific Challenges}
\label{sec:future_ai_challenges}
Learned methods face all of the challenges above and a few of their own, because the mapping from observation to decision is learned from data rather than derived.

\noindent
\textbf{Data and simulator dependence:} Labeled interference data are scarce and mostly synthetic, so reported accuracies describe the simulator as much as the method. The public NGSO-to-GSO dataset~\cite{Saifaldawla2024GenAI} has been reused by several later detectors~\cite{yang2025dualattwavenet,Li2026SatEAE,Yang2026Agon}, which makes their results comparable but ties them to one scenario generator. Semi-supervised learning~\cite{Yang2026Agon} and generative refinement~\cite{Pavitpok2026RFISegmentation} reduce the need for labels and narrow the gap to measured conditions, but only real captures close it.

\noindent
\textbf{Distribution shift and unseen interference:} Learned models degrade when the SNR or modulation differs from training~\cite{DiazAlvarez2025}, and scores do not carry over between scenarios: TrID reached an AUC of about 0.83 on the NGSO-to-GSO set~\cite{yang2025dualattwavenet} but 0.73 on a denser NGSO-to-NGSO set~\cite{Yang2026Agon}. In SatCom, the shift is structural: constellations grow, ModCods and beam plans change, and mitigation alters the observed statistics. Evaluation should therefore hold out satellites, geometries, and interference types, and deployment needs drift monitoring; domain-adversarial training~\cite{Liu2026SatelliteInterferenceRecognition} and online threshold adaptation~\cite{Li2026SatEAE} are partial remedies. Open-set recognition is well established in ML~\cite{tt_geng2021osr}, but no SatCom recognizer flags interference types unseen in training.

\noindent
\textbf{Guarantees and verification:} A reward penalty controls the mean interference, not the tail that statistical protection criteria constrain, and a learned policy can trade protection for its own objective, as a DQN handover agent did when it reduced handovers at a slightly higher average INR than a minimum-INR rule~\cite{wang2021deep}. Risk- or chance-constrained RL (e.g., with a conditional value-at-risk (CVaR) constraint) and shielding of unsafe actions can map such criteria onto learned controllers, but none of the learned controllers in our tables was evaluated against a regulatory mask, and LLM-based spectrum managers~\cite{ni2026aided,zeeshan2026enhanced} can produce plausible but unfounded outputs~\cite{ji2023hallucination}.

\noindent
\textbf{Trust and robustness:} Neither an anomaly score nor a softmax output is a calibrated probability, and none of the reviewed detectors reports calibrated confidence or explanations that an operator or administration could audit; conformal prediction offers low-cost confidence sets~\cite{angelopoulos2023conformal }.

\noindent
\textbf{On-board and distributed learning:} On-board inference must fit the power budget of the payload, e.g., with spiking networks~\cite{Eappen2025NeuromorphicInterference}, and radiation-induced faults can silently corrupt weights~\cite{furano2020towards}. Long propagation delays, short visibility windows, and intermittent links limit the number of federated rounds within a satellite pass; split learning, e.g., with MEO satellites hosting part of the model, could reduce this overhead but has not been evaluated for interference tasks. FL has been applied to LEO constellations~\cite{tt_razmi2022fl}, to satellite--terrestrial beamforming~\cite{Pala2025FedISAC}, and to receive beamforming against CFI~\cite{Saifaldawla2026FedSatBF}, but not to interference detection on SatCom links.  

\noindent
\textbf{Learning across operators:} The victim observes the interference and the source controls it, yet operators rarely share data, for commercial and security reasons: interference reports, beam positions, or the decision boundaries of a shared detector would also show a jammer where to attack, and shared model updates can be poisoned~\cite{blanchard2017byzantine}. 

\subsection{Promising Research Directions} 
\label{Sec_future_directions}

\subsubsection{Near-Term Directions}
\mbox{}

\noindent
\textbf{Operation-time compliance monitoring:} Service-based criteria~\cite{fcc2026ro} and aggregate limits~\cite{itu_res76} can only be enforced if interference is measured in operation, yet compliance is still checked mainly before launch. Operators already run monitoring stations; what is missing are detectors with a false-alarm rate low enough to support an RR Article~15 report, which administrations file in the Appendix~10 format~\cite{ITU_RR_2024}, and an extension of that format that links a detection to a classification and a geolocation estimate. A realistic first step is monitoring by the victim operator at its own GWs and at a sample of terminals, with learned detectors screening the data and an analyst confirming each event before it is reported.

\noindent
\textbf{NTN--TN coexistence in 5G bands:} An NTN beam covers tens to hundreds of kilometers, whereas a TN cell covers a few~\cite{3GPP38821}, so one beam overlaps many cells with different loads, and the delay differences across the beam prevent frame alignment with TDD cells, causing cross-link interference (Section~\ref{sec:ntn_tn_policy}). In TDD bands, three options remain: an adjacent channel subject to out-of-band PFD limits such as the SCS cap~\cite{FCC2024_28 }; a geolocation database that restricts co-channel service to areas without terrestrial deployment in the band; or guard periods sized to the residual propagation-delay variation across the beam after per-beam timing advance, whose capacity cost grows with beam size. Quantifying the costs of these options for handsets without steerable arrays remains an open research question.

\noindent
\textbf{Coordinated sharing:} Current sharing regimes rely on static limits, which fit poorly with systems that adapt power, beams, and frequencies in real time~\cite{de2025intelligent,Flor2026Emerging}, and regulatory approaches are diverging (Section~\ref{subsec:reg_gso_ngso}). Machine-readable interference budgets checked by spectrum monitoring~\cite{itu_sm2542} are attractive, but no authority spans countries whose criteria differ. The pragmatic route starts where a single authority exists: national sharing frameworks such as licensed shared access (LSA)~\cite{ECC_Report205}, and bilateral coordination agreements between operators~\cite{fcc2024sharing}, whose outcomes can be encoded as machine-readable constraints without new rules. Learning can then propose allocations, while a rule-based layer checks them against the agreed budget, monitoring flags deviations, and every decision is logged for audit. Open radio access network (Open RAN) architectures for NTN, which place scheduling and beam steering on board and longer-term policy on the ground~\cite{tt_baena2026spaceoran}, could exchange these budgets and deviation reports through standardized interfaces, provided that operators agree on what they are willing to expose.

\noindent
\textbf{Multi-operator digital twins:} Operators can already run digital twins of their networks in their own operations centers; the open problem is coupling them across operators, so that sharing decisions can be tested against the other system before they are applied~\cite{NguyenKha2026}. This requires ephemeris and beam plans that competitors share only partly, and real-time terminal location and KPI feedback that raises privacy concerns, which aggregated or federated feedback can reduce. Comparing the interference that such a twin predicts with receiver measurements over successive passes is a natural first test.

\noindent
\textbf{Trustworthy learning:} Because breaching a protection limit has regulatory consequences, learned detectors and controllers must be trustworthy, not only accurate. Besides the constrained RL and shielding (Section~\ref{sec:future_ai_challenges}), hybrid designs can embed the link budget, the array response, or the protection constraint in the learned model, e.g., by unfolding an iterative solver~\cite{Shlezinger2022MBDL}. LLMs entering spectrum management~\cite{ni2026aided,zeeshan2026enhanced,Hu2026LEMAPPO} should, for now, propose rather than decide. Standardization of AI for the radio interface is progressing in 3GPP~\cite{tr38843}, but neither 3GPP nor ITU-R has yet addressed AI for NGSO coexistence.

\subsubsection{Longer-Term Directions}
The following are at a lower technology readiness level, and their added value over existing techniques still has to be shown. \circled{1}~\textbf{ISAC} designs already share spectrum under interference constraints~\cite{Camana2025GCW,tt_jee2025isaccoex}; passively monitoring the interference received by the communication payload stays within its license, whereas active sensing of the environment may require a separate authorization, e.g., for Earth observation, and the two-way path loss limits its sensitivity at orbital ranges. \circled{2}~\textbf{RF fingerprinting} authenticates satellite transmitters (Section~\ref{Sec_detection}), even under jamming attacks~\cite{smailes2024sticky }, but has not been used to identify ground interferers. \circled{3}~\textbf{RISs}~\cite{Zheng2025MultiSatelliteRIS} still face deployment, channel estimation, and ownership questions, and \circled{4}~\textbf{terahertz ISLs} can still suffer CFI when the geometry brings an unintended transmitter into the receive beam~\cite{aliagatorrens2024modeling}. Finally, \circled{5}~\textbf{quantum} solvers have handled larger multibeam frequency-assignment instances after classical problem reduction~\cite{Dinh2025QuantumAnnealing}, and quantum RL~\cite{Ngo2026QuantumRL,silvirianti2026combating} has been demonstrated only on quantum simulators. No advantage over classical solvers has yet been shown within the time before the geometry changes.

\section{Conclusion}
\label{Sec_conclusion}

This survey reviewed interference management in SatCom across the four phases of its lifecycle (avoidance, detection, analysis, and mitigation), together with the regulatory instruments that set the protection targets, and classified representative works by the W$^{3}$H taxonomy: who acts, when, where, and how. Rather than separating model-based and learned methods, we grouped them by the question they answer.

Three findings stand out. First, interference management remains anchored in regulation and model-based engineering: coordination, EPFD and service-level criteria, exclusion angles, power control, beamforming, and geolocation carry most of the operational load, and the regulatory shift toward service-based criteria and aggregate concerns now calls for techniques whose protection can be verified during operation, not only before launch. Second, the phases are studied in isolation and on different evidence: detection and analysis hold most hardware and field results, avoidance relies on filings and simulated geometry, mitigation is evaluated almost entirely in simulation, and the phases are rarely connected into a closed loop, least of all against jamming. Third, learned methods are now common in detection, classification, and resource allocation and help most where models are incomplete or too slow, but they inherit the same evidence gap and add their own (synthetic training data, distribution shift, and no guarantee of hard limits), so they are most credible inside model-based structures. Closing these gaps requires measured validation of avoidance and mitigation, criteria and techniques for aggregate and multi-operator interference, coexistence with terrestrial 5G and D2D services, attribution of non-cooperative sources, and an end-to-end response to jamming. Progress on these fronts requires operators, regulators, and researchers to share reference scenarios, measurements, and test conditions, so that interference management can move from worst-case planning to measured, adaptive, and verifiable protection, thereby increasing the capacity and reliability of satellite
communication for the entire industry.

\bibliographystyle{IEEEtran}
\bibliography{references}

\end{document}